\documentclass[hidelinks,onefignum,onetabnum,onealgnum]{siamart251216}

\usepackage{amssymb}
\usepackage{stmaryrd}
\usepackage{mathtools}
\usepackage{booktabs}
\usepackage{caption}
\usepackage{array}
\usepackage{multirow}
\usepackage{graphicx}
\usepackage{tikz}
\usetikzlibrary{positioning,calc,shapes.geometric,decorations.pathreplacing,patterns,patterns.meta,arrows.meta}
\usepackage[numbers,sort&compress]{natbib}
\usepackage[expansion=false]{microtype}
\makeatletter
\def\XR@@dURL#1#2#3#4#5\\{\ifx\relax#4\relax\unexpanded{{#1}{#2}}\else\unexpanded{{#1}{#2}{#3}{#4}}{\XR@URL}\fi}
\makeatother
\usepackage{enumitem}
\setlist{itemsep=2pt,topsep=4pt}

\newsiamremark{remark}{Remark}
\newsiamthm{example}{Example}
\usepackage{afterpage}
\usepackage{needspace}
\usepackage{algpseudocode}
\algrenewcommand\algorithmicrequire{\textbf{Input:}}
\algrenewcommand\algorithmicensure{\textbf{Output:}}

\hypersetup{hidelinks}
\crefname{lemma}{Lemma}{Lemmas}
\crefname{theorem}{Theorem}{Theorems}
\crefname{proposition}{Proposition}{Propositions}


\newcommand{\allcount}{53}

\newcommand{\targ}[1]{(#1)}                                              %
\NewDocumentCommand{\Ng}{m o}{N_{#1}\IfValueT{#2}{\targ{#2}}}           %
\NewDocumentCommand{\Nf}{m o}{N^{+}_{#1}\IfValueT{#2}{\targ{#2}}}       %
\newcommand{\Eg}[1]{E\targ{#1}}                                        %
\newcommand{\Qg}[1]{Q\targ{#1}}                                        %
\newcommand{\ord}[1]{\sigma\targ{#1}}                                  %

\newcommand{\lfun}[2]{\ell^{\Fsup}_{#1}\targ{#2}}                               %
\newcommand{\hxy}[2]{h^{\Fsup}\targ{#1, #2}}
\newcommand{\tauxy}[2]{\tau^{\Fsup}\targ{#1, #2}}                                %

\NewDocumentCommand{\gsup}{m}{\IfBlankF{#1}{^{#1}}}
\NewDocumentCommand{\Nx}{m m o}{N\gsup{#1}_{#2}\IfValueT{#3}{\targ{#3}}}
\NewDocumentCommand{\Lx}{m m m}{L\gsup{#1}_{#2}\targ{#3}}
\NewDocumentCommand{\Mx}{m m m}{M\gsup{#1}_{#2}\targ{#3}}
\NewDocumentCommand{\flx}{m m m}{\lfloor #3 \rfloor\gsup{#1}_{#2}}

\newcommand{\Fsup}{F}   %
\NewDocumentCommand{\Mr}{m m}{M\gsup{#1}\targ{#2}}   %

\title{Minimum Degree Orderings in Linear Space\\ and Conditionally Optimal Time}
\author{Richard Samuelson\thanks{University of Florida.} \and Itay Kadosh\footnotemark[1] \and James Fairbanks\footnotemark[1]}
\headers{Minimum degree in linear space}{R. Samuelson, I. Kadosh, and J. Fairbanks}

\begin{document}
\maketitle

\begin{abstract}
The minimum degree algorithm is one of the oldest algorithms for ordering sparse symmetric matrices for Cholesky factorization. Heggernes, Eisenstat, Kumfert, and Pothen proved that standard implementations take $O(n^2 m)$ time and $O(m + n)$ space. Cummings, Fahrbach, and Fatehpuria implemented it in $O(nm)$ time and $O(n^2)$ space and proved the time is conditionally optimal under the strong exponential time hypothesis (SETH). We implement it in $O(nm)$ time and $O(m + n)$ space, matching the asymptotic complexity of the approximate minimum degree (AMD) algorithm of Amestoy, Davis, and Duff. Experiments with a minimum external degree variant show that it runs faster than AMD and computes orderings of similar quality.
\end{abstract}



\section{Introduction}\label{sec:intro}

The first step in factorizing a sparse positive-definite matrix is reordering its columns and rows with a symmetric permutation. This ordering determines the time and space needed by the subsequent numeric factorization. Finding an optimal ordering is NP-complete \cite{Yan81,ACP87,LN14}, so heuristics are used instead \cite{DRS16}. One of the oldest of these is the \emph{minimum degree algorithm}, which dates back to Tinney and Walker's work on power networks \cite{TW67}. The algorithm's name is due to Rose, who first described it in terms of graphs \cite{Ros72}.

The algorithm works on the sparsity pattern of the input matrix, a graph with $n$ vertices and $m$ edges. While the graph is nonempty, it eliminates a vertex of minimum degree, making its neighborhood into a clique and deleting it from the graph. The main difficulty in implementing the algorithm is space: eliminating a vertex can introduce more edges into the graph than it removes, so that a naive implementation requires $O(n^2)$ space \cite{HEKP01}. The Yale Sparse Matrix Package (YSMP) \cite{EGSS82} solved this problem by employing a space-efficient data structure called the quotient graph, achieving $O(n^2 m)$ time in $O(m + n)$ space \cite{HEKP01}. Liu's multiple minimum degree (MMD) algorithm \cite{Liu85} exchanged the minimum degree heuristic for \emph{minimum external degree}, finding that the variant computed better orderings. Liu's algorithm also ran in $O(n^2 m)$ time and $O(m + n)$ space \cite{HEKP01}, though it used techniques like supervariable detection and multiple elimination to improve its practical performance. Amestoy, Davis, and Duff's approximate minimum degree (AMD) algorithm \cite{ADD96} eliminated vertices of approximately minimum external degree, achieving $O(nm)$ time in $O(m + n)$ space in exchange for exactness \cite{HEKP01}. It is the default ordering algorithm of many sparse direct solvers.

Cummings, Fahrbach, and Fatehpuria's fast minimum degree (FMD) algorithm runs in $O(nm)$ time at the cost of $O(n^2)$ space \cite{CFF21}. They proved their time was conditionally optimal: under the strong exponential time hypothesis (SETH), no implementation of the minimum degree algorithm can take $O(nm^{1-\varepsilon})$ time for any $\varepsilon > 0$. FMD was the first to achieve an $O(nm)$ running time, but its space requirements make it impractical. Cummings et al.\ also describe a variant that runs in $O(nm \log n)$ time and $O(n^2)$ space. While its worst-case running time is strictly worse than that of FMD, it has the advantage of an output-sensitive bound. Writing $\Delta$ for the maximum degree of the input graph and $m^+$ for the number of edges in the \emph{filled graph} determined by the computed ordering, it runs in $O(\min\{m\sqrt{m^+}, \Delta m^+\}\log n)$ time and $O(m^+)$ space. If the variant computes a good ordering, then $m^+$ is small relative to $n^2$, and it runs quickly in comparatively little space. The AMD algorithm can also be bounded in this way, running in $O(\Delta m^+)$ time and $O(m + n)$ space \cite{ADD96}. Output-sensitive bounds like this help to explain why, in practice, ordering algorithms often run much faster than their worst case would suggest.

We implement the minimum degree algorithm in $O(nm)$ time and $O(m + n)$ space, calling our implementation the \emph{deferred minimum degree} (DMD) algorithm. To our knowledge, we are the first to achieve these bounds simultaneously. Like AMD, our implementation has the output-sensitive running time $O(\Delta m^+)$. We also implement a variant of DMD that minimizes external degree. The variant is similar to AMD but uses exact external degrees instead of approximate ones. We provide C codes of both algorithms and benchmark them against AMD on a set of $\allcount$ matrices. Both codes are faster than AMD, and the variant computes orderings of similar quality.

\section{Preliminaries}\label{sec:prelim}

In this section, we introduce some classical objects from the theory of vertex elimination, including \emph{filled graphs}, \emph{triangulation}, \emph{elimination graphs}, and \emph{quotient graphs}. We also introduce a floor function $\flx{\Fsup}{v}{\cdot}$ and show that many useful quantities factor through it. It helps to formalize a well-known fact: many quantities related to $v$ change only when a neighbor of $v$ is eliminated.

\subsection{Orderings}\label{sec:orderings}

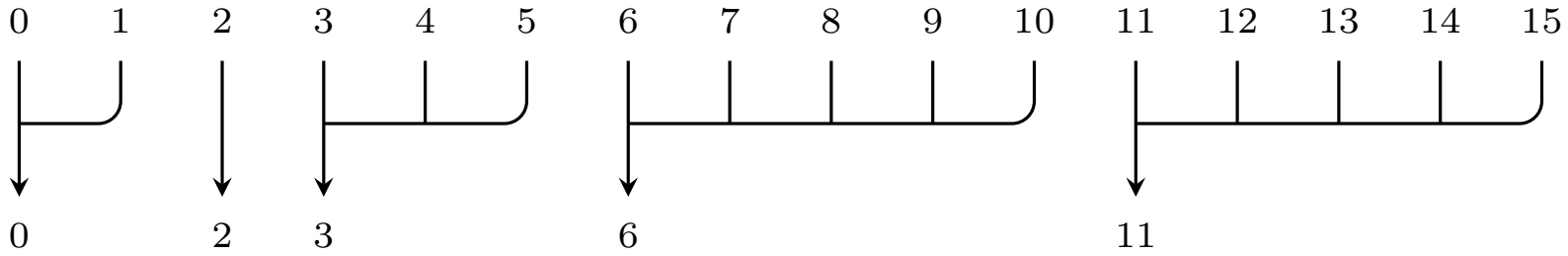
\begin{figure}[t]
\centering
\begin{tikzpicture}[
  num/.style={inner sep=0pt,minimum size=4.6mm,font=\scriptsize},
  fl/.style={>=stealth,line width=0.6pt,rounded corners=1.5mm}]
\node[num] at (0.00,0) {0};
\node[num] at (0.68,0) {1};
\node[num] at (1.36,0) {2};
\node[num] at (2.04,0) {3};
\node[num] at (2.72,0) {4};
\node[num] at (3.40,0) {5};
\node[num] at (4.08,0) {6};
\node[num] at (4.76,0) {7};
\node[num] at (5.44,0) {8};
\node[num] at (6.12,0) {9};
\node[num] at (6.80,0) {10};
\node[num] at (7.48,0) {11};
\node[num] at (8.16,0) {12};
\node[num] at (8.84,0) {13};
\node[num] at (9.52,0) {14};
\node[num] at (10.20,0) {15};
\draw[fl,->] (0.00,-0.27) -- (0.00,-1.18);
\draw[fl] (0.68,-0.27) -- (0.68,-0.69) -- (0.00,-0.69);
\draw[fl,->] (1.36,-0.27) -- (1.36,-1.18);
\draw[fl,->] (2.04,-0.27) -- (2.04,-1.18);
\draw[fl] (2.72,-0.27) -- (2.72,-0.69);
\draw[fl] (3.40,-0.27) -- (3.40,-0.69) -- (2.04,-0.69);
\draw[fl,->] (4.08,-0.27) -- (4.08,-1.18);
\draw[fl] (4.76,-0.27) -- (4.76,-0.69);
\draw[fl] (5.44,-0.27) -- (5.44,-0.69);
\draw[fl] (6.12,-0.27) -- (6.12,-0.69);
\draw[fl] (6.80,-0.27) -- (6.80,-0.69) -- (4.08,-0.69);
\draw[fl,->] (7.48,-0.27) -- (7.48,-1.18);
\draw[fl] (8.16,-0.27) -- (8.16,-0.69);
\draw[fl] (8.84,-0.27) -- (8.84,-0.69);
\draw[fl] (9.52,-0.27) -- (9.52,-0.69);
\draw[fl] (10.20,-0.27) -- (10.20,-0.69) -- (7.48,-0.69);
\node[num] at (0.00,-1.44) {0};
\node[num] at (1.36,-1.44) {2};
\node[num] at (2.04,-1.44) {3};
\node[num] at (4.08,-1.44) {6};
\node[num] at (7.48,-1.44) {11};
\end{tikzpicture}
\caption{A subset $S = \{2, 3, 6, 11\}$ and its floor function $\flx{S}{}{\cdot}$.}
\label{fig:subset}
\end{figure}

Let $V = \{1, \dots, n\}$. Every subset $S \subseteq V$ with elements $v_1 < \dots < v_k$ partitions the set $\{0\} \cup V$ into half-open intervals $[v_0, v_1), \dots, [v_k, v_{k + 1})$, where $v_0 = 0$ and $v_{k + 1} = n + 1$. For all numbers $0 \le x \le n$, we write $\flx{S}{}{x}$ for the greatest element of $\{0\} \cup S$ less than or equal to $x$, so that $x$ lies in the interval $[v_i, v_{i + 1})$ with $v_i = \flx{S}{}{x}$ (\cref{fig:subset}). The floor function $\flx{S}{}{\cdot}$ is nondecreasing and constant on each interval:
\[
0 = \flx{S}{}{0} \le \dots \le \flx{S}{}{n} = v_k.
\]
Furthermore, subsets $S, T \subseteq V$ have $S \subseteq T$ if and only if $\flx{S}{}{\cdot} \le \flx{T}{}{\cdot}$. \Cref{cor:push} shows that any function of $S \cap [1, \cdot]$ or $S \cap (\cdot, n]$ factors through $\flx{S}{}{\cdot}$.

\begin{lemma}\label{cor:push}
Let $S \subseteq V$. For all numbers $0 \le x, y \le n$, the following are equivalent:
\begin{enumerate}[label=(\alph*)]
\item $\flx{S}{}{x} = \flx{S}{}{y}$;
\item $S \cap [1, x] = S \cap [1, y]$;
\item $S \cap (x, n] = S \cap (y, n]$.
\end{enumerate}
\end{lemma}
\begin{proof}
Each statement says that no number $z \in S$ has $x < z \le y$ or ${y < z \le x}$.
\end{proof}

\subsection{Graphs}\label{sec:ordered}

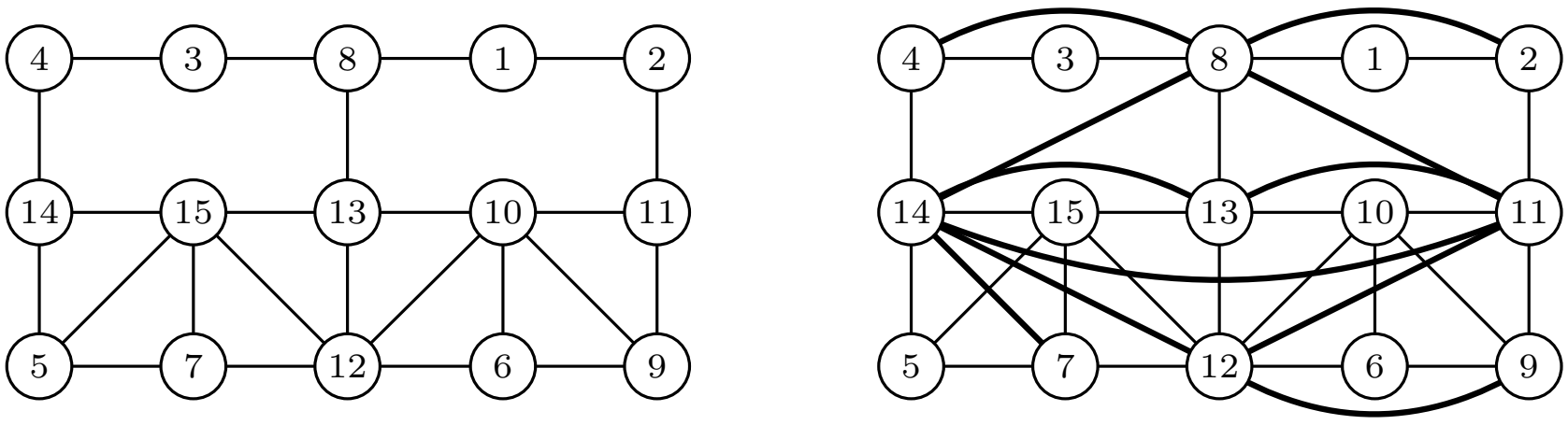
\begin{figure}[t]
\centering
\begin{tikzpicture}[baseline=0pt,
  vx/.style={circle,draw,fill=white,line width=0.6pt,inner sep=0pt,minimum size=4.6mm,font=\scriptsize},
  ge/.style={line width=0.6pt}]
\draw[ge] (3.28,0.00) to (4.37,0.00);
\draw[ge] (3.28,0.00) to (2.18,0.00);
\draw[ge] (4.37,0.00) to (4.37,-1.09);
\draw[ge] (1.09,0.00) to (0.00,0.00);
\draw[ge] (1.09,0.00) to (2.18,0.00);
\draw[ge] (0.00,0.00) to (0.00,-1.09);
\draw[ge] (0.00,-2.18) to (1.09,-2.18);
\draw[ge] (0.00,-2.18) to (0.00,-1.09);
\draw[ge] (0.00,-2.18) to (1.09,-1.09);
\draw[ge] (3.28,-2.18) to (4.37,-2.18);
\draw[ge] (3.28,-2.18) to (3.28,-1.09);
\draw[ge] (3.28,-2.18) to (2.18,-2.18);
\draw[ge] (1.09,-2.18) to (2.18,-2.18);
\draw[ge] (1.09,-2.18) to (1.09,-1.09);
\draw[ge] (2.18,0.00) to (2.18,-1.09);
\draw[ge] (4.37,-2.18) to (3.28,-1.09);
\draw[ge] (4.37,-2.18) to (4.37,-1.09);
\draw[ge] (3.28,-1.09) to (4.37,-1.09);
\draw[ge] (3.28,-1.09) to (2.18,-2.18);
\draw[ge] (3.28,-1.09) to (2.18,-1.09);
\draw[ge] (2.18,-2.18) to (2.18,-1.09);
\draw[ge] (2.18,-2.18) to (1.09,-1.09);
\draw[ge] (2.18,-1.09) to (1.09,-1.09);
\draw[ge] (0.00,-1.09) to (1.09,-1.09);
\node[vx] at (3.28,0.00) {1};
\node[vx] at (4.37,0.00) {2};
\node[vx] at (1.09,0.00) {3};
\node[vx] at (0.00,0.00) {4};
\node[vx] at (0.00,-2.18) {5};
\node[vx] at (3.28,-2.18) {6};
\node[vx] at (1.09,-2.18) {7};
\node[vx] at (2.18,0.00) {8};
\node[vx] at (4.37,-2.18) {9};
\node[vx] at (3.28,-1.09) {10};
\node[vx] at (4.37,-1.09) {11};
\node[vx] at (2.18,-2.18) {12};
\node[vx] at (2.18,-1.09) {13};
\node[vx] at (0.00,-1.09) {14};
\node[vx] at (1.09,-1.09) {15};
\end{tikzpicture}\hspace{1.2cm}\begin{tikzpicture}[baseline=0pt,
  vx/.style={circle,draw,fill=white,line width=0.6pt,inner sep=0pt,minimum size=4.6mm,font=\scriptsize},
  ge/.style={line width=0.6pt},
  fe/.style={line width=1.2pt}]
\draw[ge] (3.28,0.00) to (4.37,0.00);
\draw[ge] (3.28,0.00) to (2.18,0.00);
\draw[fe] (4.37,0.00) to[bend right=32] (2.18,0.00);
\draw[ge] (4.37,0.00) to (4.37,-1.09);
\draw[ge] (1.09,0.00) to (0.00,0.00);
\draw[ge] (1.09,0.00) to (2.18,0.00);
\draw[fe] (0.00,0.00) to[bend left=32] (2.18,0.00);
\draw[ge] (0.00,0.00) to (0.00,-1.09);
\draw[ge] (0.00,-2.18) to (1.09,-2.18);
\draw[ge] (0.00,-2.18) to (0.00,-1.09);
\draw[ge] (0.00,-2.18) to (1.09,-1.09);
\draw[ge] (3.28,-2.18) to (4.37,-2.18);
\draw[ge] (3.28,-2.18) to (3.28,-1.09);
\draw[ge] (3.28,-2.18) to (2.18,-2.18);
\draw[ge] (1.09,-2.18) to (2.18,-2.18);
\draw[fe] (1.09,-2.18) to (0.00,-1.09);
\draw[ge] (1.09,-2.18) to (1.09,-1.09);
\draw[fe] (2.18,0.00) to (4.37,-1.09);
\draw[ge] (2.18,0.00) to (2.18,-1.09);
\draw[fe] (2.18,0.00) to (0.00,-1.09);
\draw[ge] (4.37,-2.18) to (3.28,-1.09);
\draw[ge] (4.37,-2.18) to (4.37,-1.09);
\draw[fe] (4.37,-2.18) to[bend left=32] (2.18,-2.18);
\draw[ge] (3.28,-1.09) to (4.37,-1.09);
\draw[ge] (3.28,-1.09) to (2.18,-2.18);
\draw[ge] (3.28,-1.09) to (2.18,-1.09);
\draw[fe] (4.37,-1.09) to (2.18,-2.18);
\draw[fe] (4.37,-1.09) to[bend right=32] (2.18,-1.09);
\draw[fe] (4.37,-1.09) to[bend left=22] (0.00,-1.09);
\draw[ge] (2.18,-2.18) to (2.18,-1.09);
\draw[fe] (2.18,-2.18) to (0.00,-1.09);
\draw[ge] (2.18,-2.18) to (1.09,-1.09);
\draw[fe] (2.18,-1.09) to[bend right=32] (0.00,-1.09);
\draw[ge] (2.18,-1.09) to (1.09,-1.09);
\draw[ge] (0.00,-1.09) to (1.09,-1.09);
\node[vx] at (3.28,0.00) {1};
\node[vx] at (4.37,0.00) {2};
\node[vx] at (1.09,0.00) {3};
\node[vx] at (0.00,0.00) {4};
\node[vx] at (0.00,-2.18) {5};
\node[vx] at (3.28,-2.18) {6};
\node[vx] at (1.09,-2.18) {7};
\node[vx] at (2.18,0.00) {8};
\node[vx] at (4.37,-2.18) {9};
\node[vx] at (3.28,-1.09) {10};
\node[vx] at (4.37,-1.09) {11};
\node[vx] at (2.18,-2.18) {12};
\node[vx] at (2.18,-1.09) {13};
\node[vx] at (0.00,-1.09) {14};
\node[vx] at (1.09,-1.09) {15};
\end{tikzpicture}
\caption{A graph $G$ (left) and its monotone transitive extension $F$ (right).}
\label{fig:graph}\label{fig:filled}
\end{figure}

Let $G$ be a graph on $V$. For all vertices $v$, we write $\Nx{G}{v}$ for the closed neighborhood of $v$ in $G$, and $\Lx{G}{v}{x}$ and $\Nx{G}{v}[x]$ for the intersections $\Nx{G}{v} \cap [1, x]$ and $\Nx{G}{v} \cap (x, n]$, so that $\Nx{G}{v} = \Lx{G}{v}{v} \sqcup \Nx{G}{v}[v]$. The sets $\Lx{G}{v}{v}$ and $\Nx{G}{v}[v]$ are respectively the closed lower neighborhood and open higher neighborhood of $v$; the latter is also called the monotone neighborhood of $v$. Both $\Lx{G}{v}{x}$ and $\Nx{G}{v}[x]$ are monotone in $x$, in opposite directions:
\[
\begin{array}{rcccccccl}
\emptyset & = & \Lx{G}{v}{0} & \subseteq & \cdots & \subseteq & \Lx{G}{v}{n} & = & \Nx{G}{v}, \\
\Nx{G}{v} & = & \Nx{G}{v}[0] & \supseteq & \cdots & \supseteq & \Nx{G}{v}[n] & = & \emptyset.
\end{array}
\]
We write $\flx{G}{v}{x}$ for $\flx{S}{}{x}$ with $S = \Nx{G}{v}$. \Cref{cor:push} shows that any function of $\Lx{G}{v}{\cdot}$ or $\Nx{G}{v}[\cdot]$ factors through $\flx{G}{v}{\cdot}$.

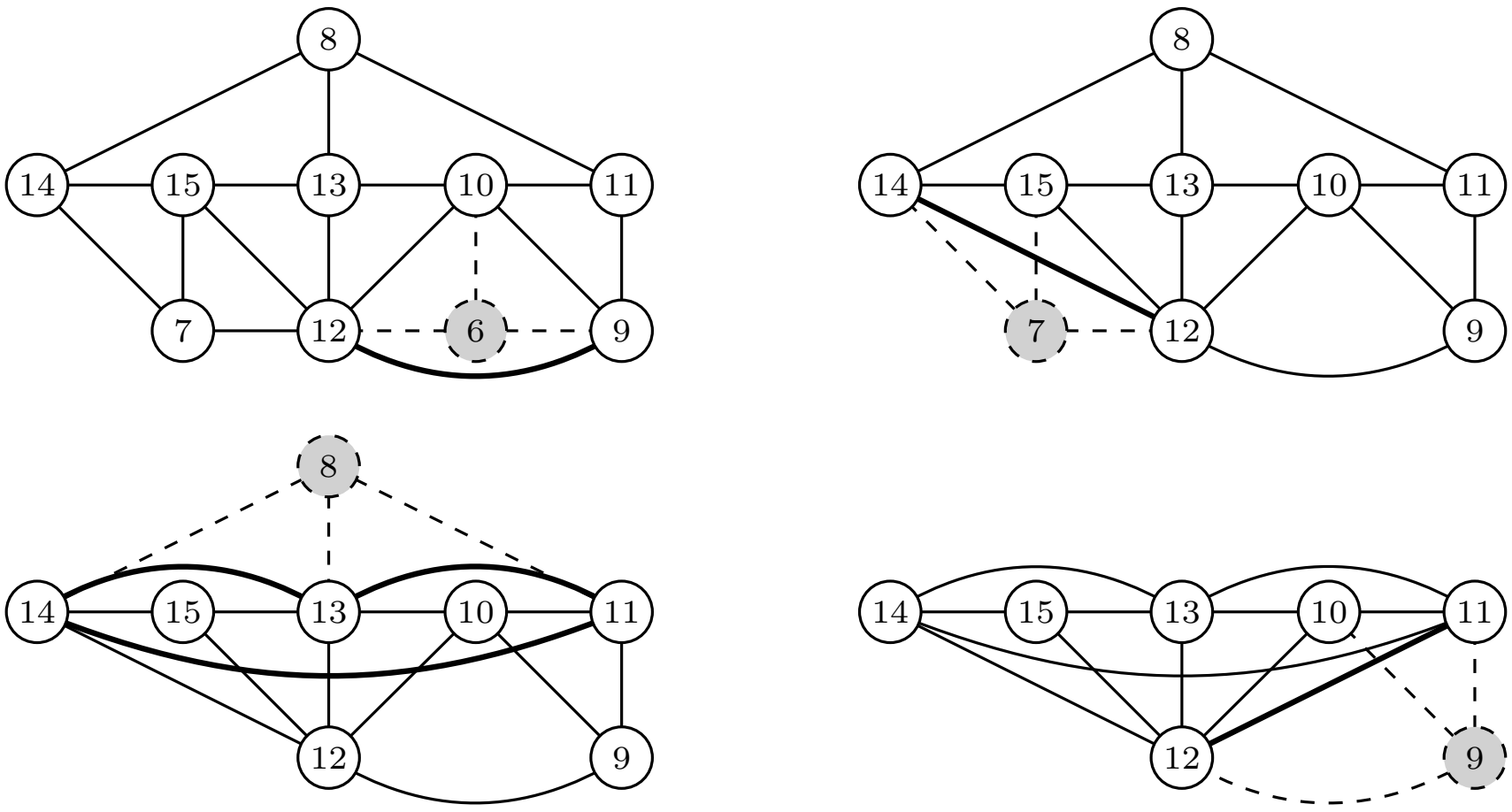
\begin{figure}[t]
\centering
\begin{minipage}[b]{0.49\linewidth}
\centering
\begin{tikzpicture}[
  vx/.style={circle,draw,fill=white,line width=0.6pt,inner sep=0pt,minimum size=4.6mm,font=\scriptsize},
  rv/.style={circle,draw,dashed,fill=white,line width=0.6pt,inner sep=0pt,minimum size=4.6mm,font=\scriptsize},
  ge/.style={line width=0.6pt},
  rm/.style={line width=0.6pt,dashed},
  ad/.style={line width=1.2pt}]
\useasboundingbox (-0.30,-2.55) rectangle (4.67,0.38);
\draw[ge] (1.09,-2.18) to (2.18,-2.18);
\draw[ge] (1.09,-2.18) to (0.00,-1.09);
\draw[ge] (1.09,-2.18) to (1.09,-1.09);
\draw[ge] (2.18,0.00) to (4.37,-1.09);
\draw[ge] (2.18,0.00) to (2.18,-1.09);
\draw[ge] (2.18,0.00) to (0.00,-1.09);
\draw[ge] (4.37,-2.18) to (3.28,-1.09);
\draw[ge] (4.37,-2.18) to (4.37,-1.09);
\draw[ge] (3.28,-1.09) to (4.37,-1.09);
\draw[ge] (3.28,-1.09) to (2.18,-2.18);
\draw[ge] (3.28,-1.09) to (2.18,-1.09);
\draw[ge] (2.18,-2.18) to (2.18,-1.09);
\draw[ge] (2.18,-2.18) to (1.09,-1.09);
\draw[ge] (2.18,-1.09) to (1.09,-1.09);
\draw[ge] (0.00,-1.09) to (1.09,-1.09);
\draw[rm] (3.28,-2.18) to (4.37,-2.18);
\draw[rm] (3.28,-2.18) to (3.28,-1.09);
\draw[rm] (3.28,-2.18) to (2.18,-2.18);
\draw[ad] (4.37,-2.18) to[bend left=32] (2.18,-2.18);
\node[rv,fill=black!18] at (3.28,-2.18) {6};
\node[vx] at (1.09,-2.18) {7};
\node[vx] at (2.18,0.00) {8};
\node[vx] at (4.37,-2.18) {9};
\node[vx] at (3.28,-1.09) {10};
\node[vx] at (4.37,-1.09) {11};
\node[vx] at (2.18,-2.18) {12};
\node[vx] at (2.18,-1.09) {13};
\node[vx] at (0.00,-1.09) {14};
\node[vx] at (1.09,-1.09) {15};
\end{tikzpicture}
\end{minipage}%
\begin{minipage}[b]{0.49\linewidth}
\centering
\begin{tikzpicture}[
  vx/.style={circle,draw,fill=white,line width=0.6pt,inner sep=0pt,minimum size=4.6mm,font=\scriptsize},
  rv/.style={circle,draw,dashed,fill=white,line width=0.6pt,inner sep=0pt,minimum size=4.6mm,font=\scriptsize},
  ge/.style={line width=0.6pt},
  rm/.style={line width=0.6pt,dashed},
  ad/.style={line width=1.2pt}]
\useasboundingbox (-0.30,-2.55) rectangle (4.67,0.38);
\draw[ge] (2.18,0.00) to (4.37,-1.09);
\draw[ge] (2.18,0.00) to (2.18,-1.09);
\draw[ge] (2.18,0.00) to (0.00,-1.09);
\draw[ge] (4.37,-2.18) to (3.28,-1.09);
\draw[ge] (4.37,-2.18) to (4.37,-1.09);
\draw[ge] (4.37,-2.18) to[bend left=32] (2.18,-2.18);
\draw[ge] (3.28,-1.09) to (4.37,-1.09);
\draw[ge] (3.28,-1.09) to (2.18,-2.18);
\draw[ge] (3.28,-1.09) to (2.18,-1.09);
\draw[ge] (2.18,-2.18) to (2.18,-1.09);
\draw[ge] (2.18,-2.18) to (1.09,-1.09);
\draw[ge] (2.18,-1.09) to (1.09,-1.09);
\draw[ge] (0.00,-1.09) to (1.09,-1.09);
\draw[rm] (1.09,-2.18) to (2.18,-2.18);
\draw[rm] (1.09,-2.18) to (0.00,-1.09);
\draw[rm] (1.09,-2.18) to (1.09,-1.09);
\draw[ad] (2.18,-2.18) to (0.00,-1.09);
\node[rv,fill=black!18] at (1.09,-2.18) {7};
\node[vx] at (2.18,0.00) {8};
\node[vx] at (4.37,-2.18) {9};
\node[vx] at (3.28,-1.09) {10};
\node[vx] at (4.37,-1.09) {11};
\node[vx] at (2.18,-2.18) {12};
\node[vx] at (2.18,-1.09) {13};
\node[vx] at (0.00,-1.09) {14};
\node[vx] at (1.09,-1.09) {15};
\end{tikzpicture}
\end{minipage}

\vspace{1.5ex}
\begin{minipage}[b]{0.49\linewidth}
\centering
\begin{tikzpicture}[
  vx/.style={circle,draw,fill=white,line width=0.6pt,inner sep=0pt,minimum size=4.6mm,font=\scriptsize},
  rv/.style={circle,draw,dashed,fill=white,line width=0.6pt,inner sep=0pt,minimum size=4.6mm,font=\scriptsize},
  ge/.style={line width=0.6pt},
  rm/.style={line width=0.6pt,dashed},
  ad/.style={line width=1.2pt}]
\useasboundingbox (-0.30,-2.55) rectangle (4.67,0.38);
\draw[ge] (4.37,-2.18) to (3.28,-1.09);
\draw[ge] (4.37,-2.18) to (4.37,-1.09);
\draw[ge] (4.37,-2.18) to[bend left=32] (2.18,-2.18);
\draw[ge] (3.28,-1.09) to (4.37,-1.09);
\draw[ge] (3.28,-1.09) to (2.18,-2.18);
\draw[ge] (3.28,-1.09) to (2.18,-1.09);
\draw[ge] (2.18,-2.18) to (2.18,-1.09);
\draw[ge] (2.18,-2.18) to (0.00,-1.09);
\draw[ge] (2.18,-2.18) to (1.09,-1.09);
\draw[ge] (2.18,-1.09) to (1.09,-1.09);
\draw[ge] (0.00,-1.09) to (1.09,-1.09);
\draw[rm] (2.18,0.00) to (4.37,-1.09);
\draw[rm] (2.18,0.00) to (2.18,-1.09);
\draw[rm] (2.18,0.00) to (0.00,-1.09);
\draw[ad] (4.37,-1.09) to[bend right=32] (2.18,-1.09);
\draw[ad] (4.37,-1.09) to[bend left=22] (0.00,-1.09);
\draw[ad] (2.18,-1.09) to[bend right=32] (0.00,-1.09);
\node[rv,fill=black!18] at (2.18,0.00) {8};
\node[vx] at (4.37,-2.18) {9};
\node[vx] at (3.28,-1.09) {10};
\node[vx] at (4.37,-1.09) {11};
\node[vx] at (2.18,-2.18) {12};
\node[vx] at (2.18,-1.09) {13};
\node[vx] at (0.00,-1.09) {14};
\node[vx] at (1.09,-1.09) {15};
\end{tikzpicture}
\end{minipage}%
\begin{minipage}[b]{0.49\linewidth}
\centering
\begin{tikzpicture}[
  vx/.style={circle,draw,fill=white,line width=0.6pt,inner sep=0pt,minimum size=4.6mm,font=\scriptsize},
  rv/.style={circle,draw,dashed,fill=white,line width=0.6pt,inner sep=0pt,minimum size=4.6mm,font=\scriptsize},
  ge/.style={line width=0.6pt},
  rm/.style={line width=0.6pt,dashed},
  ad/.style={line width=1.2pt}]
\useasboundingbox (-0.30,-2.55) rectangle (4.67,0.38);
\draw[ge] (3.28,-1.09) to (4.37,-1.09);
\draw[ge] (3.28,-1.09) to (2.18,-2.18);
\draw[ge] (3.28,-1.09) to (2.18,-1.09);
\draw[ge] (4.37,-1.09) to[bend right=32] (2.18,-1.09);
\draw[ge] (4.37,-1.09) to[bend left=22] (0.00,-1.09);
\draw[ge] (2.18,-2.18) to (2.18,-1.09);
\draw[ge] (2.18,-2.18) to (0.00,-1.09);
\draw[ge] (2.18,-2.18) to (1.09,-1.09);
\draw[ge] (2.18,-1.09) to[bend right=32] (0.00,-1.09);
\draw[ge] (2.18,-1.09) to (1.09,-1.09);
\draw[ge] (0.00,-1.09) to (1.09,-1.09);
\draw[rm] (4.37,-2.18) to (3.28,-1.09);
\draw[rm] (4.37,-2.18) to (4.37,-1.09);
\draw[rm] (4.37,-2.18) to[bend left=32] (2.18,-2.18);
\draw[ad] (4.37,-1.09) to (2.18,-2.18);
\node[rv,fill=black!18] at (4.37,-2.18) {9};
\node[vx] at (3.28,-1.09) {10};
\node[vx] at (4.37,-1.09) {11};
\node[vx] at (2.18,-2.18) {12};
\node[vx] at (2.18,-1.09) {13};
\node[vx] at (0.00,-1.09) {14};
\node[vx] at (1.09,-1.09) {15};
\end{tikzpicture}
\end{minipage}
\caption{The elimination graphs of $\Eg{x}$ of $G$ (\cref{fig:graph}) for $6 \le x \le 9$, with $x$ shaded.}
\label{fig:tri}
\end{figure}

A graph $F$ on $V$ is \emph{filled} if $\Nx{F}{v}[v]$ is a clique for every vertex $v$. Filled graphs are also called monotone transitive, and every graph $G$ has a smallest filled supergraph $F = G^+$ called its \emph{monotone transitive extension} \cite{Ros72} (\cref{fig:filled}). $F$ may be obtained from $G$ by a process called \emph{triangulation}, which constructs a filtration
\begin{equation}\label{eq:filtration}
G = \Eg{0} \subseteq \dots \subseteq \Eg{n} = F
\end{equation}
in which each graph $\Eg{v - 1}$ yields its successor $\Eg{v}$ by making the higher neighborhood $\Nx{\Fsup}{v}[v]$ into a clique (\cref{fig:tri}). The minimum degree algorithm computes this triangulation greedily, selecting the vertex $v$ to have minimum degree in the subgraph of $\Eg{v - 1}$ induced by $[v, n]$. That subgraph is called an \emph{elimination graph} \cite{Par61, Ros72}. For all vertices $v \le x$, the set $\Nx{\Fsup}{v}[x]$ is a clique in $\Eg{x}$, and hence a clique in its elimination graph as well. The set $\{\Nx{\Fsup}{v}[x] : 1 \le v \le x\}$ of cliques covers the edges of the elimination graph not already in $G$.

For all vertices $v$, we write $\Nx{E}{v}[x, y]$ for the set $\Nx{H}{v}[y]$ with $H = \Eg{x}$. If $x = y < v$, then this is the closed neighborhood of $v$ in the elimination graph of $\Eg{x}$. The set $\Nx{E}{v}[x, y]$ is nondecreasing in $x$ and nonincreasing in $y$:
\[
\newcommand{\vsub}{\rotatebox[origin=c]{90}{$\subseteq$}}
\begin{array}{rcccccccl}
\Nx{G}{v} & = & \Nx{E}{v}[0, 0] & \subseteq & \cdots & \subseteq & \Nx{E}{v}[n, 0] & = & \Nx{\Fsup}{v} \\
& & \vsub & & & & \vsub & & \\
& & \vdots & & \ddots & & \vdots & & \\
& & \vsub & & & & \vsub & & \\
\emptyset & = & \Nx{E}{v}[0, n] & \subseteq & \cdots & \subseteq & \Nx{E}{v}[n, n] & = & \emptyset
\end{array}
\]
Furthermore, the sets $\Nx{E}{v}[\cdot, \cdot]$ can be computed from the neighborhoods of $G$ and $F$. If $v \le x$, then $\Nx{E}{v}[x, y] = \Nx{\Fsup}{v}[y]$. If $x \le v, y$, then
\begin{equation}\label{eq:reachL}
\Nx{E}{v}[x, y] = \Nx{G}{v}[y] \cup \bigcup_{t \in \Lx{\Fsup}{v}{x}} \Nx{\Fsup}{t}[y].
\end{equation}
\Cref{lem:down} relates the floor functions $\flx{\Fsup}{u}{\cdot}$ and $\flx{\Fsup}{v}{\cdot}$ for vertices $u$ and $v$. \Cref{lem:least} shows that $\Nx{E}{v}[\cdot, \cdot]$ factors through $\flx{\Fsup}{v}{\cdot}$.

\begin{lemma}\label{lem:down}
Let $F$ be a filled graph, and let $u \in \Lx{\Fsup}{v}{v}$. For all numbers $u \le x \le n$, we have $\flx{\Fsup}{u}{x} = \flx{\Fsup}{u}{\flx{\Fsup}{v}{x}}$.
\end{lemma}
\begin{proof}
The vertices $\flx{\Fsup}{u}{x}$ and $v$ both lie in $\Nx{\Fsup}{u}[u] \cup \{u\}$, which is a clique since $F$ is filled, so $\flx{\Fsup}{u}{x} \in \Nx{\Fsup}{v}$. Since also $\flx{\Fsup}{u}{x} \le x$, we have $\flx{\Fsup}{u}{x} \in \Lx{\Fsup}{v}{x}$, so $\flx{\Fsup}{u}{x} \le \flx{\Fsup}{v}{x} \le x$, and hence $\flx{\Fsup}{u}{x} = \flx{\Fsup}{u}{\flx{\Fsup}{v}{x}}$.
\end{proof}

\begin{lemma}\label{lem:least}
Let $G$ be a graph with $F = G^+$. For all vertices $v$ and numbers $0 \le x, y \le n$, we have $\Nx{E}{v}[\flx{\Fsup}{v}{x}, \flx{\Fsup}{v}{y}] = \Nx{E}{v}[x, y]$.
\end{lemma}
\begin{proof}
Each graph $\Eg{u}$ with $\flx{\Fsup}{v}{x} < u \le x$ is obtained from its predecessor by making $\Nx{\Fsup}{u}[u]$ into a clique. This adds edges at $v$ only if $u \in \Nx{\Fsup}{v}$ and $u < v$, and no such $u$ exists (\cref{cor:push}), so $\Nx{E}{v}[\flx{\Fsup}{v}{x}, y] = \Nx{E}{v}[x, y] \subseteq \Nx{\Fsup}{v}[y]$ for all $y$. Since $\Nx{\Fsup}{v}[\flx{\Fsup}{v}{y}] = \Nx{\Fsup}{v}[y]$ (\cref{cor:push}), we have $\Nx{E}{v}[\flx{\Fsup}{v}{x}, \flx{\Fsup}{v}{y}] = \Nx{E}{v}[x, y]$.
\end{proof}

\subsection{Elements}\label{sec:components}

For all numbers $0 \le x \le n$, the vertices in $(x, n]$ are called the \emph{variables} of $G$ at $x$; they are the vertices of the elimination graph of $\Eg{x}$. The subgraph of $G$ induced by $[1, x]$ has zero or more connected components, each of which may be identified with its greatest vertex, called an \emph{element} of $G$ at $x$. All the graphs in the filtration \eqref{eq:filtration} share the same connected components, so they all have the same elements at $x$; we write $\Mr{}{x}$ for this set. Every vertex in $[1, x]$ lies in a single component, and each component contains a single element at $x$. The map $[1, x] \twoheadrightarrow \Mr{}{x}$ taking vertices to their elements is a surjection, and it can be computed by iterating the floor map $v \mapsto \flx{\Fsup}{v}{x}$ until convergence (\cref{lem:life}). The unions $\Mr{}{\cdot} \sqcup (\cdot, n]$ form a cofiltration
\begin{equation}\label{eq:cofiltration}
V = \Mr{}{0} \sqcup (0, n] \twoheadrightarrow \dots \twoheadrightarrow \Mr{}{n} \sqcup (n, n] = \Mr{}{n}
\end{equation}
in which each map $\Mr{}{x} \sqcup (x, n] \twoheadrightarrow \Mr{}{y} \sqcup (y, n]$ with $x \le y$ is a surjection taking the vertices $v$ in $(y, n]$ to themselves and the vertices $v$ in $\Mr{}{x} \sqcup (x, y]$ to their elements in $\Mr{}{y}$.

\begin{figure}[t]
\centering
\begin{minipage}[b]{0.49\linewidth}
\centering
\begin{tikzpicture}[
  vx/.style={circle,draw,fill=white,line width=0.6pt,inner sep=0pt,minimum size=4.6mm,font=\scriptsize},
  el/.style={circle,draw,fill=white,line width=0.6pt,inner sep=0pt,minimum size=4.6mm,font=\scriptsize},
  rv/.style={circle,draw,dashed,fill=white,line width=0.6pt,inner sep=0pt,minimum size=4.6mm,font=\scriptsize},
  ge/.style={line width=0.6pt},
  rm/.style={line width=0.6pt,dashed},
  ad/.style={line width=1.2pt}]
\useasboundingbox (-0.30,-2.55) rectangle (4.67,0.38);
\draw[ge] (4.37,0.00) to (2.18,0.00);
\draw[ge] (4.37,0.00) to (4.37,-1.09);
\draw[ge] (0.00,0.00) to (2.18,0.00);
\draw[ge] (0.00,0.00) to (0.00,-1.09);
\draw[ge] (0.00,-2.18) to (1.09,-2.18);
\draw[ge] (0.00,-2.18) to (0.00,-1.09);
\draw[ge] (0.00,-2.18) to (1.09,-1.09);
\draw[ge] (3.28,-2.18) to (4.37,-2.18);
\draw[ge] (3.28,-2.18) to (3.28,-1.09);
\draw[ge] (3.28,-2.18) to (2.18,-2.18);
\draw[ge] (1.09,-2.18) to (2.18,-2.18);
\draw[ge] (1.09,-2.18) to (1.09,-1.09);
\draw[ge] (2.18,0.00) to (2.18,-1.09);
\draw[ge] (4.37,-2.18) to (3.28,-1.09);
\draw[ge] (4.37,-2.18) to (4.37,-1.09);
\draw[ge] (3.28,-1.09) to (4.37,-1.09);
\draw[ge] (3.28,-1.09) to (2.18,-2.18);
\draw[ge] (3.28,-1.09) to (2.18,-1.09);
\draw[ge] (2.18,-2.18) to (2.18,-1.09);
\draw[ge] (2.18,-2.18) to (1.09,-1.09);
\draw[ge] (2.18,-1.09) to (1.09,-1.09);
\draw[ge] (0.00,-1.09) to (1.09,-1.09);
\node[el] at (4.37,0.00) {2};
\node[el] at (0.00,0.00) {4};
\node[el] at (0.00,-2.18) {5};
\node[el,fill=black!18] at (3.28,-2.18) {6};
\node[vx] at (1.09,-2.18) {7};
\node[vx] at (2.18,0.00) {8};
\node[vx] at (4.37,-2.18) {9};
\node[vx] at (3.28,-1.09) {10};
\node[vx] at (4.37,-1.09) {11};
\node[vx] at (2.18,-2.18) {12};
\node[vx] at (2.18,-1.09) {13};
\node[vx] at (0.00,-1.09) {14};
\node[vx] at (1.09,-1.09) {15};
\end{tikzpicture}
\end{minipage}%
\begin{minipage}[b]{0.49\linewidth}
\centering
\begin{tikzpicture}[
  vx/.style={circle,draw,fill=white,line width=0.6pt,inner sep=0pt,minimum size=4.6mm,font=\scriptsize},
  el/.style={circle,draw,fill=white,line width=0.6pt,inner sep=0pt,minimum size=4.6mm,font=\scriptsize},
  rv/.style={circle,draw,dashed,fill=white,line width=0.6pt,inner sep=0pt,minimum size=4.6mm,font=\scriptsize},
  ge/.style={line width=0.6pt},
  rm/.style={line width=0.6pt,dashed},
  ad/.style={line width=1.2pt}]
\useasboundingbox (-0.30,-2.55) rectangle (4.67,0.38);
\draw[ge] (4.37,0.00) to (2.18,0.00);
\draw[ge] (4.37,0.00) to (4.37,-1.09);
\draw[ge] (0.00,0.00) to (2.18,0.00);
\draw[ge] (0.00,0.00) to (0.00,-1.09);
\draw[ge] (3.28,-2.18) to (4.37,-2.18);
\draw[ge] (3.28,-2.18) to (3.28,-1.09);
\draw[ge] (3.28,-2.18) to (2.18,-2.18);
\draw[ge] (1.09,-2.18) to (2.18,-2.18);
\draw[ge] (1.09,-2.18) to (1.09,-1.09);
\draw[ge] (2.18,0.00) to (2.18,-1.09);
\draw[ge] (4.37,-2.18) to (3.28,-1.09);
\draw[ge] (4.37,-2.18) to (4.37,-1.09);
\draw[ge] (3.28,-1.09) to (4.37,-1.09);
\draw[ge] (3.28,-1.09) to (2.18,-2.18);
\draw[ge] (3.28,-1.09) to (2.18,-1.09);
\draw[ge] (2.18,-2.18) to (2.18,-1.09);
\draw[ge] (2.18,-2.18) to (1.09,-1.09);
\draw[ge] (2.18,-1.09) to (1.09,-1.09);
\draw[ge] (0.00,-1.09) to (1.09,-1.09);
\draw[rm] (0.00,-2.18) to (1.09,-2.18);
\draw[rm] (0.00,-2.18) to (0.00,-1.09);
\draw[rm] (0.00,-2.18) to (1.09,-1.09);
\draw[ad] (1.09,-2.18) to (0.00,-1.09);
\node[el] at (4.37,0.00) {2};
\node[el] at (0.00,0.00) {4};
\node[rv] at (0.00,-2.18) {5};
\node[el] at (3.28,-2.18) {6};
\node[el,fill=black!18] at (1.09,-2.18) {7};
\node[vx] at (2.18,0.00) {8};
\node[vx] at (4.37,-2.18) {9};
\node[vx] at (3.28,-1.09) {10};
\node[vx] at (4.37,-1.09) {11};
\node[vx] at (2.18,-2.18) {12};
\node[vx] at (2.18,-1.09) {13};
\node[vx] at (0.00,-1.09) {14};
\node[vx] at (1.09,-1.09) {15};
\end{tikzpicture}
\end{minipage}

\vspace{1.5ex}
\begin{minipage}[b]{0.49\linewidth}
\centering
\begin{tikzpicture}[
  vx/.style={circle,draw,fill=white,line width=0.6pt,inner sep=0pt,minimum size=4.6mm,font=\scriptsize},
  el/.style={circle,draw,fill=white,line width=0.6pt,inner sep=0pt,minimum size=4.6mm,font=\scriptsize},
  rv/.style={circle,draw,dashed,fill=white,line width=0.6pt,inner sep=0pt,minimum size=4.6mm,font=\scriptsize},
  ge/.style={line width=0.6pt},
  rm/.style={line width=0.6pt,dashed},
  ad/.style={line width=1.2pt}]
\useasboundingbox (-0.30,-2.55) rectangle (4.67,0.38);
\draw[ge] (3.28,-2.18) to (4.37,-2.18);
\draw[ge] (3.28,-2.18) to (3.28,-1.09);
\draw[ge] (3.28,-2.18) to (2.18,-2.18);
\draw[ge] (1.09,-2.18) to (2.18,-2.18);
\draw[ge] (1.09,-2.18) to (0.00,-1.09);
\draw[ge] (1.09,-2.18) to (1.09,-1.09);
\draw[ge] (2.18,0.00) to (2.18,-1.09);
\draw[ge] (4.37,-2.18) to (3.28,-1.09);
\draw[ge] (4.37,-2.18) to (4.37,-1.09);
\draw[ge] (3.28,-1.09) to (4.37,-1.09);
\draw[ge] (3.28,-1.09) to (2.18,-2.18);
\draw[ge] (3.28,-1.09) to (2.18,-1.09);
\draw[ge] (2.18,-2.18) to (2.18,-1.09);
\draw[ge] (2.18,-2.18) to (1.09,-1.09);
\draw[ge] (2.18,-1.09) to (1.09,-1.09);
\draw[ge] (0.00,-1.09) to (1.09,-1.09);
\draw[rm] (4.37,0.00) to (2.18,0.00);
\draw[rm] (4.37,0.00) to (4.37,-1.09);
\draw[rm] (0.00,0.00) to (2.18,0.00);
\draw[rm] (0.00,0.00) to (0.00,-1.09);
\draw[ad] (2.18,0.00) to (4.37,-1.09);
\draw[ad] (2.18,0.00) to (0.00,-1.09);
\node[rv] at (4.37,0.00) {2};
\node[rv] at (0.00,0.00) {4};
\node[el] at (3.28,-2.18) {6};
\node[el] at (1.09,-2.18) {7};
\node[el,fill=black!18] at (2.18,0.00) {8};
\node[vx] at (4.37,-2.18) {9};
\node[vx] at (3.28,-1.09) {10};
\node[vx] at (4.37,-1.09) {11};
\node[vx] at (2.18,-2.18) {12};
\node[vx] at (2.18,-1.09) {13};
\node[vx] at (0.00,-1.09) {14};
\node[vx] at (1.09,-1.09) {15};
\end{tikzpicture}
\end{minipage}%
\begin{minipage}[b]{0.49\linewidth}
\centering
\begin{tikzpicture}[
  vx/.style={circle,draw,fill=white,line width=0.6pt,inner sep=0pt,minimum size=4.6mm,font=\scriptsize},
  el/.style={circle,draw,fill=white,line width=0.6pt,inner sep=0pt,minimum size=4.6mm,font=\scriptsize},
  rv/.style={circle,draw,dashed,fill=white,line width=0.6pt,inner sep=0pt,minimum size=4.6mm,font=\scriptsize},
  ge/.style={line width=0.6pt},
  rm/.style={line width=0.6pt,dashed},
  ad/.style={line width=1.2pt}]
\useasboundingbox (-0.30,-2.55) rectangle (4.67,0.38);
\draw[ge] (1.09,-2.18) to (2.18,-2.18);
\draw[ge] (1.09,-2.18) to (0.00,-1.09);
\draw[ge] (1.09,-2.18) to (1.09,-1.09);
\draw[ge] (2.18,0.00) to (4.37,-1.09);
\draw[ge] (2.18,0.00) to (2.18,-1.09);
\draw[ge] (2.18,0.00) to (0.00,-1.09);
\draw[ge] (4.37,-2.18) to (3.28,-1.09);
\draw[ge] (4.37,-2.18) to (4.37,-1.09);
\draw[ge] (3.28,-1.09) to (4.37,-1.09);
\draw[ge] (3.28,-1.09) to (2.18,-2.18);
\draw[ge] (3.28,-1.09) to (2.18,-1.09);
\draw[ge] (2.18,-2.18) to (2.18,-1.09);
\draw[ge] (2.18,-2.18) to (1.09,-1.09);
\draw[ge] (2.18,-1.09) to (1.09,-1.09);
\draw[ge] (0.00,-1.09) to (1.09,-1.09);
\draw[rm] (3.28,-2.18) to (4.37,-2.18);
\draw[rm] (3.28,-2.18) to (3.28,-1.09);
\draw[rm] (3.28,-2.18) to (2.18,-2.18);
\draw[ad] (4.37,-2.18) to[bend left=32] (2.18,-2.18);
\node[rv] at (3.28,-2.18) {6};
\node[el] at (1.09,-2.18) {7};
\node[el] at (2.18,0.00) {8};
\node[el,fill=black!18] at (4.37,-2.18) {9};
\node[vx] at (3.28,-1.09) {10};
\node[vx] at (4.37,-1.09) {11};
\node[vx] at (2.18,-2.18) {12};
\node[vx] at (2.18,-1.09) {13};
\node[vx] at (0.00,-1.09) {14};
\node[vx] at (1.09,-1.09) {15};
\end{tikzpicture}
\end{minipage}
\caption{The quotient graphs $\Qg{x}$ of $G$ (\cref{fig:graph}) for $6 \le x \le 9$, with $x$ shaded.}
\label{fig:quotient}
\end{figure}
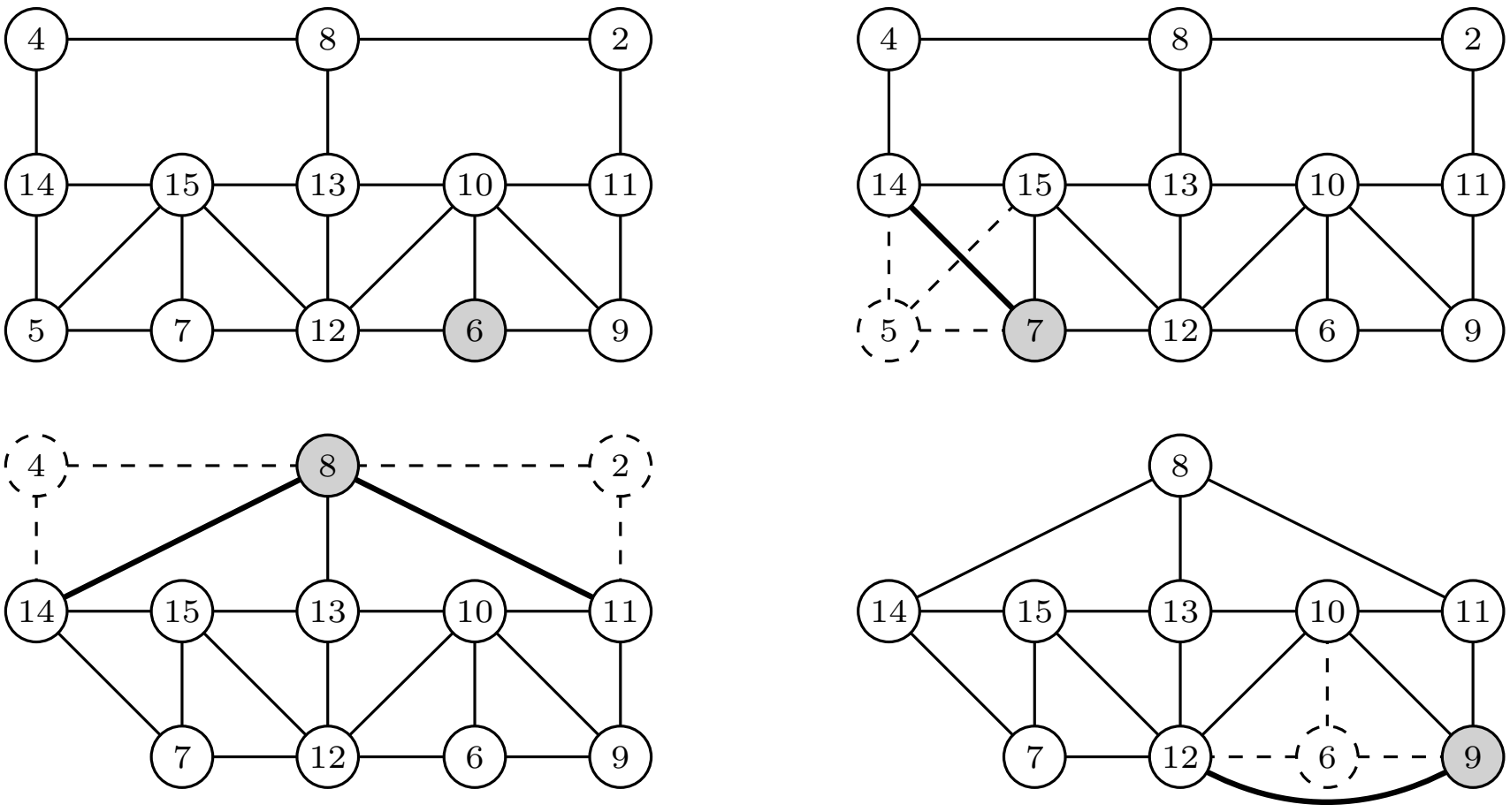

For all $v \in \Mr{}{x}$, the higher neighborhood $\Nx{\Fsup}{v}[v] = \Nx{\Fsup}{v}[x]$ is a clique in $\Eg{x}$ consisting entirely of variables, and hence a clique in its elimination graph as well. The set $\{\Nx{\Fsup}{v}[x] : v \in \Mr{}{x}\}$ of cliques covers the edges of the elimination graph not already in $G$. Every element at $x$ is less than or equal to $x$, so the cover $\{\Nx{\Fsup}{v}[x] : v \in \Mr{}{x}\}$ is no larger than the cover $\{\Nx{\Fsup}{v}[x] : 1 \le v \le x\}$ in \cref{sec:ordered}. The name \emph{element} comes from the finite element method, where each element matrix couples its nodes into a clique \cite{Spe78, DR83}.

For all vertices $v$, we write $\Mx{\Fsup}{v}{x}$ for the intersection $\Nx{\Fsup}{v} \cap \Mr{}{x}$. The union in \eqref{eq:reachL} can be restricted to $\Mx{\Fsup}{v}{x}$, so that
\begin{equation}\label{eq:reach}
\Nx{E}{v}[x, y] = \Nx{G}{v}[y] \cup \bigcup_{t \in \Mx{\Fsup}{v}{x}} \Nx{\Fsup}{t}[y]
\end{equation}
whenever $x \le v, y$. \Cref{lem:newest} shows that $\Mx{\Fsup}{v}{\cdot}$ factors through $\flx{\Fsup}{v}{\cdot}$ below $v$.

\begin{theorem}\label{lem:life}
Let $G$ be a graph with $F = G^+$. For all numbers $0 \le x \le n$, $\Mr{}{x}$ is the set of fixed points of the map $v \mapsto \flx{\Fsup}{v}{x}$.
\end{theorem}
\begin{proof}
A vertex $u$ lies in $\Mr{}{x}$ if and only if it is the maximum of its connected component in the subgraph of $G$ induced by $[1, x]$, i.e., if every path through this subgraph starting at $u$ ends at a vertex less than or equal to $u$. By \cite[Lemma 4]{RTL76}, this holds if and only if there is no $w \in \Nx{\Fsup}{u}$ with $u < w \le x$, i.e., $\flx{\Fsup}{u}{x} = u$.
\end{proof}

\begin{lemma}\label{lem:newest}
Let $F$ be a filled graph. For all vertices $v$ and numbers $0 \le x \le v$, we have $\Mx{\Fsup}{v}{\flx{\Fsup}{v}{x}} = \Mx{\Fsup}{v}{x}$.
\end{lemma}
\begin{proof}
Let $u \in \Lx{\Fsup}{v}{\flx{\Fsup}{v}{x}} = \Lx{\Fsup}{v}{x}$ (\cref{cor:push}). Then $u \in \Lx{\Fsup}{v}{v}$ and $u \le \flx{\Fsup}{v}{x} \le x$, so $\flx{\Fsup}{u}{x} = \flx{\Fsup}{u}{\flx{\Fsup}{v}{x}}$ (\cref{lem:down}). Hence, $u \in \Mr{}{\flx{\Fsup}{v}{x}} \Leftrightarrow u = \flx{\Fsup}{u}{\flx{\Fsup}{v}{x}} = \flx{\Fsup}{u}{x} \Leftrightarrow u \in \Mr{}{x}$ (\cref{lem:life}).
\end{proof}

\begin{corollary}\label{cor:newest}
Let $F$ be a filled graph. For all vertices $v$ and numbers $0 \le x \le v$, $\flx{\Fsup}{v}{x}$ is the greatest number in $\{0\} \cup \Mx{\Fsup}{v}{x}$.
\end{corollary}
\begin{proof}
Write $u = \flx{\Fsup}{v}{x}$. If $u = 0$, then $\Mx{\Fsup}{v}{x}$ is empty. Otherwise, $\flx{\Fsup}{u}{u} = u$, so $u \in \Mr{}{u}$ (\cref{lem:life}). Furthermore, $u \in \Nx{\Fsup}{v}$, so $u \in \Mx{\Fsup}{v}{u} = \Mx{\Fsup}{v}{x}$ (\cref{lem:newest}). Every vertex in $\Mx{\Fsup}{v}{u} = \Mx{\Fsup}{v}{x}$ is less than or equal to $u$, so $u$ is the greatest vertex.
\end{proof}

\subsection{Quotient graphs}\label{sec:quotient}

Due to space constraints, it is impractical for algorithms to explicitly store elimination graphs. The standard alternative is to work with a cofiltration
\[
G = \Qg{0} \twoheadrightarrow \Qg{1} \twoheadrightarrow \dots \twoheadrightarrow \Qg{n}
\]
of \emph{quotient graphs} \cite{GL79} (\cref{fig:quotient}), in which each graph $\Qg{x}$ is obtained from its predecessor by contracting the lesser neighbors of $x$ into $x$. The vertices of $\Qg{x}$ are $\Mr{}{x} \sqcup (x, n]$, the elements and variables at $x$, and each map $\Qg{x} \twoheadrightarrow \Qg{y}$ with $x \le y$ is given by its counterpart in the cofiltration \eqref{eq:cofiltration}. The map $\Qg{x} \twoheadrightarrow \Qg{y}$ can collapse edges into single vertices, so it is only a graph homomorphism if we regard $\Qg{x}$ and $\Qg{y}$ as reflexive.

The closed neighborhood of a vertex $v$ in $\Qg{x}$ is
\[
\Nx{\Qg{x}}{v} =
\begin{cases}
\Nx{G}{v}[x] \sqcup \Mx{\Fsup}{v}{x} & \text{if } x < v, \\
\Nx{\Fsup}{v}[v] \sqcup \{v\} & \text{if } x \ge v,
\end{cases}
\]
and we write $\Mx{Q}{v}{x}$ and $\Nx{Q}{v}[x]$ for the sets $\Lx{H}{v}{x}$ and $\Nx{H}{v}[x]$ with $H = \Qg{x}$, so that
\[
\Mx{Q}{v}{x} =
\begin{cases}
\Mx{\Fsup}{v}{x} & \text{if } x < v, \\
\{v\} & \text{if } x \ge v,
\end{cases}
\qquad
\Nx{Q}{v}[x] =
\begin{cases}
\Nx{G}{v}[x] & \text{if } x < v, \\
\Nx{\Fsup}{v}[v] & \text{if } x \ge v.
\end{cases}
\]
$\Nx{Q}{v}[x]$ is the set of variables adjacent to $v$ (including $v$, if $v$ is itself a variable), and $\Mx{Q}{v}{x}$ is the set of elements adjacent to $v$ (including $v$, if $v$ is itself an element). $\Qg{x}$ has no more edges than $G$, and the elimination graph of $\Eg{x}$ can be derived from $\Qg{x}$ using \eqref{eq:reach}.

\begin{theorem}[\cite{GL79}]\label{thm:quotsize}
Let $G$ be a graph with $F = G^+$. For all numbers $0 \le x \le n$, $\Qg{x}$ has at most $m$ edges, and every variable $v$ at $x$ satisfies $|\Nx{Q}{v}[x]| + |\Mx{Q}{v}{x}| \le |\Nx{G}{v}|$.
\end{theorem}

\subsection{Elimination forests}\label{sec:forest}

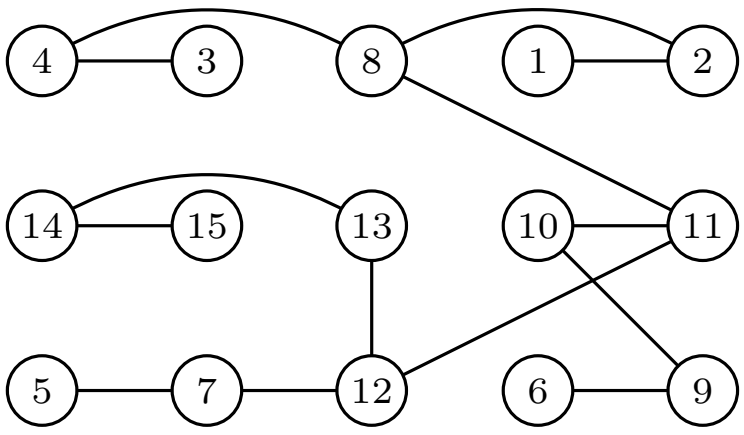
\begin{figure}[t]
\centering
\begin{tikzpicture}[baseline=0pt,
  vx/.style={circle,draw,fill=white,line width=0.6pt,inner sep=0pt,minimum size=4.6mm,font=\scriptsize},
  ge/.style={line width=0.6pt},
  fe/.style={line width=1.2pt}]
\draw[ge] (3.28,0.00) to (4.37,0.00);
\draw[ge] (4.37,0.00) to[bend right=32] (2.18,0.00);
\draw[ge] (1.09,0.00) to (0.00,0.00);
\draw[ge] (0.00,0.00) to[bend left=32] (2.18,0.00);
\draw[ge] (0.00,-2.18) to (1.09,-2.18);
\draw[ge] (3.28,-2.18) to (4.37,-2.18);
\draw[ge] (1.09,-2.18) to (2.18,-2.18);
\draw[ge] (2.18,0.00) to (4.37,-1.09);
\draw[ge] (4.37,-2.18) to (3.28,-1.09);
\draw[ge] (3.28,-1.09) to (4.37,-1.09);
\draw[ge] (4.37,-1.09) to (2.18,-2.18);
\draw[ge] (2.18,-2.18) to (2.18,-1.09);
\draw[ge] (2.18,-1.09) to[bend right=32] (0.00,-1.09);
\draw[ge] (0.00,-1.09) to (1.09,-1.09);
\node[vx] at (3.28,0.00) {1};
\node[vx] at (4.37,0.00) {2};
\node[vx] at (1.09,0.00) {3};
\node[vx] at (0.00,0.00) {4};
\node[vx] at (0.00,-2.18) {5};
\node[vx] at (3.28,-2.18) {6};
\node[vx] at (1.09,-2.18) {7};
\node[vx] at (2.18,0.00) {8};
\node[vx] at (4.37,-2.18) {9};
\node[vx] at (3.28,-1.09) {10};
\node[vx] at (4.37,-1.09) {11};
\node[vx] at (2.18,-2.18) {12};
\node[vx] at (2.18,-1.09) {13};
\node[vx] at (0.00,-1.09) {14};
\node[vx] at (1.09,-1.09) {15};
\end{tikzpicture}
\caption{The elimination forest of $F$ (\cref{fig:graph}).}
\label{fig:forest}
\end{figure}

For all vertices $v$, we write $p^{\Fsup}_v$ for the minimum of $\Nx{\Fsup}{v}[v] \cup \{n + 1\}$, calling it the \emph{parent} of $v$. The parent of $v$ is a vertex if and only if $\Nx{\Fsup}{v}[v] \neq \emptyset$, in which case $v \to p^{\Fsup}_v$ is an edge in $F$. The spanning subgraph of $F$ consisting of these edges is a forest called the \emph{elimination forest} \cite{Sch82, Liu90} of $F$ (\cref{fig:forest}). For all numbers $0 \le x \le n$, both $F$ and its elimination forest have the same connected components when restricted to the interval $[1, x]$, and each component is a subtree of the elimination forest rooted at an element in $\Mr{}{x}$. If $F$ is connected, then its elimination forest is connected as well, in which case it is usually called an elimination tree. \Cref{lem:roots,lem:children} relate the elimination forest to the elements in $\Mr{}{x}$ and $\Mx{\Fsup}{v}{v - 1}$.

\begin{lemma}\label{lem:roots}
Let $G$ be a graph with $F = G^+$. For all vertices $v$ and numbers $0 \le x \le n$, we have $v \in \Mr{}{x}$ if and only if $v \le x < p^{\Fsup}_v$.
\end{lemma}
\begin{proof}
By \cref{lem:life}, $v \in \Mr{}{x}$ if and only if $\flx{\Fsup}{v}{x} = v$, i.e. $v \le x$ and no vertex of $\Nx{\Fsup}{v}[v]$ is at most $x$. This is $v \le x < p^{\Fsup}_v$.
\end{proof}

\begin{lemma}\label{lem:children}
Let $G$ be a graph with $F = G^+$. For every vertex $v$, $\Mx{\Fsup}{v}{v - 1}$ is the set of children of $v$, i.e. the vertices $u$ with $p^{\Fsup}_u = v$.
\end{lemma}
\begin{proof}
$u \in \Mx{\Fsup}{v}{v - 1}$ if and only if $u \in \Nx{\Fsup}{v}$ and $u < v \le p^{\Fsup}_u$ (\cref{lem:roots}), i.e. $v = p^{\Fsup}_u$.
\end{proof}

\section{Minimum degree}\label{sec:md}

In this section, we study the minimum degree algorithm and minimum degree orderings, showing that they yield degeneracy ordered filled graphs. We describe the deferred minimum degree algorithm and compare it to a similar one by Park and Park \cite{ParkPark1998, PDPK02}.

\subsection{Degeneracy}\label{sec:degen}

Let $F$ be a filled graph. The natural ordering $(1, \dots, n)$ is a \emph{degeneracy ordering} of $F$ if every vertex $x$ has minimum degree in the subgraph of $F$ induced by $[x, n]$, i.e. $|\Nx{\Fsup}{x}[x - 1]| \le |\Nx{\Fsup}{v}[x - 1]|$ for all $x \le v$. We call $F$ \emph{degeneracy ordered} if it has this property.

For all numbers $0 \le x < y \le n$, we write $\hxy{x}{y}$ for one plus the core number of $y$ in the subgraph of $F$ induced by $(x, n]$ \cite{MB83}. If $F$ is degeneracy ordered, it is equal to
\[
\hxy{x}{y} = \bigvee_{w = x + 1}^{y} |\Nx{\Fsup}{w}[w - 1]|.
\]
For all $x \ge y$, we write $\hxy{x}{y} = 0$. The function $h^{\Fsup}$ is a directed ultrametric, satisfying $\hxy{x}{x} = 0$ and $\hxy{x}{z} \le \hxy{x}{y} \vee \hxy{y}{z}$ for all $x$, $y$, and $z$. It is nonincreasing in its first argument and nondecreasing in its second:
\[
\newcommand{\vle}{\rotatebox[origin=c]{90}{$\le$}}
\begin{array}{rcccccccl}
0 & = & \hxy{0}{0} & \le & \cdots & \le & \hxy{0}{n} & \le & n \\
& & \vle & & & & \vle & & \\
& & \vdots & & \ddots & & \vdots & & \\
& & \vle & & & & \vle & & \\
0 & = & \hxy{n}{0} & \le & \cdots & \le & \hxy{n}{n} & = & 0
\end{array}
\]
We write $\tauxy{x}{a}$ for the least number $x \le y < n$ with $a < |\Nx{\Fsup}{y + 1}[y]|$, or $n$ if there are no numbers with this property. $h^{\Fsup}$ and $\tau^{\Fsup}$ form an adjunction, satisfying $\hxy{x}{y} \le a \Leftrightarrow y \le \tauxy{x}{a}$ for all $0 \le x, y, a \le n$. $\tau^{\Fsup}$ is nondecreasing in both arguments:
\[
\newcommand{\vlet}{\rotatebox[origin=c]{-90}{$\le$}}
\begin{array}{rcccccccl}
0 & = & \tauxy{0}{0} & \le & \cdots & \le & \tauxy{0}{n} & = & n \\
& & \vlet & & & & \vlet & & \\
& & \vdots & & \ddots & & \vdots & & \\
& & \vlet & & & & \vlet & & \\
n & = & \tauxy{n}{0} & \le & \cdots & \le & \tauxy{n}{n} & = & n
\end{array}
\]
Furthermore, each slice $\tau^{\Fsup}(\cdot, a)$ is constant on the intervals $[x, \tauxy{x}{a}]$.

We invite readers to think of $x$ as a time and $\hxy{x}{y}$ as a measure of difficulty. Each closed higher degree $|\Nx{\Fsup}{x}[x - 1]|$ measures an obstacle that needs to be traversed to get from time $x - 1$ to time $x$. The difficulty $\hxy{x}{y}$ measures the largest obstacle traversed between times $x$ and $y$. The time $\tauxy{x}{a}$ is the farthest one can get from time $x$ without traversing an obstacle larger than $a$. The adjunction says that time $y$ can be reached in this way if and only if $\hxy{x}{y} \le a$. Starting anywhere in $[x, \tauxy{x}{a}]$ gets one just as far.

\Cref{lem:nonexp} shows that the closed higher degree $|\Nx{\Fsup}{x}[x - 1]|$ falls by at most one from each vertex to the next. \Cref{lem:core} shows that the running maximum $\hxy{0}{z}$ is at most the closed degree $|\Nx{\Fsup}{z}|$. \Cref{thm:edge} shows that if the running maximum $\hxy{0}{x}$ strictly dominates its final term $|\Nx{\Fsup}{x}[x - 1]|$, then the vertices $x - 1$ and $x$ must be neighbors. \Cref{cor:window} shows that, for all vertices $v$ and consecutive numbers $x < y$ in $\{0\} \cup \Lx{\Fsup}{v}{v}$, the difference $\hxy{0}{\cdot} - \hxy{x}{\cdot}$ is constant on $(x, y]$.

\begin{lemma}\label{lem:nonexp}\label{lem:height}
Let $F$ be degeneracy ordered. For all vertices $x \le y$, $|\Nx{\Fsup}{x}[x - 1]| - |\Nx{\Fsup}{y}[y - 1]| \le y - x$.
\end{lemma}
\begin{proof}
Let $x \le y$ be vertices. Then $|\Nx{\Fsup}{x}[x - 1]| \le |\Nx{\Fsup}{y}[x - 1]| \le |\Nx{\Fsup}{y}[y - 1]| + y - x$.
\end{proof}

\begin{lemma}\label{lem:core}
Let $F$ be degeneracy ordered. For every vertex $z$, $\hxy{0}{z} \le |\Nx{\Fsup}{z}|$.
\end{lemma}
\begin{proof}
For every vertex $y \le z$, $|\Nx{\Fsup}{y}[y - 1]| \le |\Nx{\Fsup}{z}[y - 1]| \le |\Nx{\Fsup}{z}|$.
\end{proof}

\begin{theorem}\label{thm:edge}
Let $F$ be degeneracy ordered. For all vertices $x \le y$, $\hxy{x - 1}{y} < \hxy{0}{y} \Rightarrow x - 1 \in \Nx{\Fsup}{x}$. In particular, $|\Nx{\Fsup}{x}[x - 1]| < \hxy{0}{x} \Rightarrow x - 1 \in \Nx{\Fsup}{x}$.
\end{theorem}
\begin{proof}
We prove the contrapositive. Let $x > 1$ be a vertex with $x - 1 \notin \Nx{\Fsup}{x}$. Every path $(x - k, \dots, x - 1)$ of consecutive vertices must be disjoint from $\Nx{\Fsup}{x}$, since $x - i \in \Nx{\Fsup}{x}$ implies $x - i + 1 \in \Nx{\Fsup}{x}$ and so on, up to $x - 1$. Hence, for all $0 \le i \le k$, $|\Nx{\Fsup}{x - i}[x - i - 1]| \le |\Nx{\Fsup}{x}[x - i - 1]| = |\Nx{\Fsup}{x}[x - 1]|$. By induction on missing edges, $|\Nx{\Fsup}{x}[x - 1]| = \hxy{0}{x}$. For all vertices $x \le y$, $\hxy{0}{y} = \hxy{0}{x} \vee \hxy{x}{y} = |\Nx{\Fsup}{x}[x - 1]| \vee \hxy{x}{y} = \hxy{x - 1}{y}$.
\end{proof}

\begin{corollary}\label{cor:window}
Let $F$ be degeneracy ordered. For all $0 \le x < v \le n$, we have $\hxy{0}{\flx{\Fsup}{v}{x} + 1} - \hxy{\flx{\Fsup}{v}{x}}{\flx{\Fsup}{v}{x} + 1} = \hxy{0}{x + 1} - \hxy{\flx{\Fsup}{v}{x}}{x + 1}$.
\end{corollary}
\begin{proof}
Since $F$ is filled, no vertex in the interval $(\flx{\Fsup}{v}{x}, x]$ neighbors $\flx{\Fsup}{v}{x}$, since that vertex would also neighbor $v$. If $x = \flx{\Fsup}{v}{x}$, the two sides are equal. Otherwise, \cref{thm:edge} gives $\hxy{\flx{\Fsup}{v}{x}}{\flx{\Fsup}{v}{x} + 1} = \hxy{0}{\flx{\Fsup}{v}{x} + 1}$ and $\hxy{\flx{\Fsup}{v}{x}}{x + 1} = \hxy{0}{x + 1}$, so both sides are $0$.
\end{proof}

\subsection{Minimum degree algorithms}\label{sec:mdalgs}

The minimum degree algorithm takes as input a graph $G$ and computes an ordering $\sigma = (\ord{1}, \dots, \ord{n})$ of its vertices, called a \emph{minimum degree ordering} of $G$. We identify each vertex $\ord{i}$ with its position $i$ in the ordering, so that $\sigma$ is the natural ordering $(1, \dots, n)$. The algorithm ensures that every vertex $x$ has minimum degree in the elimination graph of $\Eg{x - 1}$, i.e. $|\Nx{E}{x}[x - 1, x - 1]| \le |\Nx{E}{v}[x - 1, x - 1]|$ for all $x \le v$. If $F = G^+$, then $|\Nx{\Fsup}{x}[x - 1]| = |\Nx{E}{x}[x - 1, x - 1]|$ and $|\Nx{E}{v}[x - 1, x - 1]| \le |\Nx{\Fsup}{v}[x - 1]|$, so $F$ is degeneracy ordered.

The minimum degree algorithm can be implemented to run in $O(n^2 m)$ time and $O(m + n)$ space. At step $0$, initialize $Q \leftarrow \Qg{0} = G$ and a priority queue holding every vertex $v$ with its degree $|\Nx{E}{v}[0, 0]| = |\Nx{G}{v}|$. The algorithm ensures that, at the end of step $x$, $Q$ is the quotient graph $\Qg{x}$ and the priority queue holds every vertex $x < v$ with its degree $|\Nx{E}{v}[x, x]|$. At step $x \ge 1$, delete a vertex $x$ of minimum degree from the queue and set $Q$ to $\Qg{x}$. For all neighbors $v \in \Nx{Q}{x}[x] = \Nx{\Fsup}{x}[x]$, delete $v$ from the queue, compute the degree $|\Nx{E}{v}[x, x]|$ using \eqref{eq:reach}, and insert $v$ into the queue with this priority.

The most expensive part of this approach is the degree update, which requires traversing each neighborhood in the union \eqref{eq:reach}. Techniques like supervariable detection and multiple elimination, which appear in Liu's MMD algorithm \cite{Liu85}, help to defray the cost, improving the algorithm's practical performance without reducing its asymptotic complexity \cite{HEKP01}. Amestoy, Davis, and Duff's AMD algorithm \cite{ADD96} achieves $O(nm)$ time at the cost of exactness, maintaining a priority queue of upper bounds \cite{HEKP01}. Cummings, Fahrbach, and Fatehpuria's FMD algorithm \cite{CFF21} achieves $O(nm)$ time at the cost of $O(n^2)$ space.

\begin{algorithm}[t]
\caption{The deferred minimum degree algorithm.}
\label{alg:dmd}
\begin{algorithmic}[1]
\Require a graph $G$ on $V$
\Ensure a minimum degree ordering of $G$
\State $Q \gets G$
\State initialize an empty degree queue
\State initialize a deferred queue holding every vertex with priority $1$
\State \Call{UpdateDegreeQueue}{$0$}
\For{$x = 1, \dots, n$}
  \State delete a vertex $x$ of minimum degree from the degree queue
  \State record its priority $|\Nx{\Fsup}{x}[x - 1]|$
  \State $Q \gets \Qg{x}$
  \State \Call{UpdateDeferredQueue}{$x$}
  \State \Call{UpdateDegreeQueue}{$x$}
\EndFor
\end{algorithmic}
\end{algorithm}

Park and Park's MDOL algorithm \cite{ParkPark1998, PDPK02} attacks the problem differently. Instead of storing a single priority queue, it stores a pair, which we call the \emph{degree} and \emph{deferred} queues. The degree queue stores degrees $|\Nx{E}{v}[x, x]|$, and the deferred queue stores lower bounds $1 \le b_v(x) \le |\Nx{E}{v}[x, x]|$, which can be computed cheaply. Our \emph{deferred minimum degree algorithm} (\cref{alg:dmd}) takes the same approach. At step $0$, initialize $Q \leftarrow \Qg{0} = G$, an empty degree queue, and a deferred queue holding every vertex $v$ with priority $1$. Vertices in the degree queue have the priority $|\Nx{E}{v}[x, x]|$, and vertices in the deferred queue have the priority $b_v(x)$. At step $x \ge 1$, delete a vertex $x$ of minimum degree from the degree queue and record its priority $|\Nx{\Fsup}{x}[x - 1]|$. Then set $Q$ to $\Qg{x}$. For all neighbors $v \in \Nx{Q}{x}[x] = \Nx{\Fsup}{x}[x]$, delete $v$ from its queue, compute the lower bound $b_v(x)$, and insert $v$ into the deferred queue with this priority. At the end of every step, while the deferred queue contains a vertex with priority less than or equal to every priority in the degree queue, delete a minimum priority vertex $v$ from the deferred queue, compute its degree $|\Nx{E}{v}[x, x]|$ using \eqref{eq:reach}, and insert $v$ into the degree queue with this priority.

Since the algorithm only evaluates $b_v(x)$ at $x \in \{0\} \cup \Nx{\Fsup}{v}$, we can define $b_v(x) := b_v(\flx{\Fsup}{v}{x})$ elsewhere. This remains a lower bound to the degree $|\Nx{E}{v}[x, x]|$ because $\Nx{E}{v}[x, x] = \Nx{E}{v}[\flx{\Fsup}{v}{x}, \flx{\Fsup}{v}{x}]$. We also assume that $b_v(0) = 1$, so the initial priorities in the deferred queue are correct. The lower bound $b_v(x) = \lfun{v}{x}$ introduced in \cref{sec:bounds} has both properties already (\cref{lem:linv}).

\begin{theorem}\label{thm:mdcorrect}\label{thm:correct}
The deferred minimum degree algorithm computes minimum degree orderings.
\end{theorem}
\begin{proof}
The degree of a vertex can only change if it is the neighbor of an eliminated vertex, in which case it is placed in the deferred queue with a correct lower bound. So both degrees and lower bounds are correct at the end of every step. The degree of an eliminated vertex is less than or equal to the degree of every vertex in the degree queue and, by the while loop at the end of each step, the lower bound of every vertex in the deferred queue. So it has minimum degree.
\end{proof}

\subsection{Events}\label{sec:events}

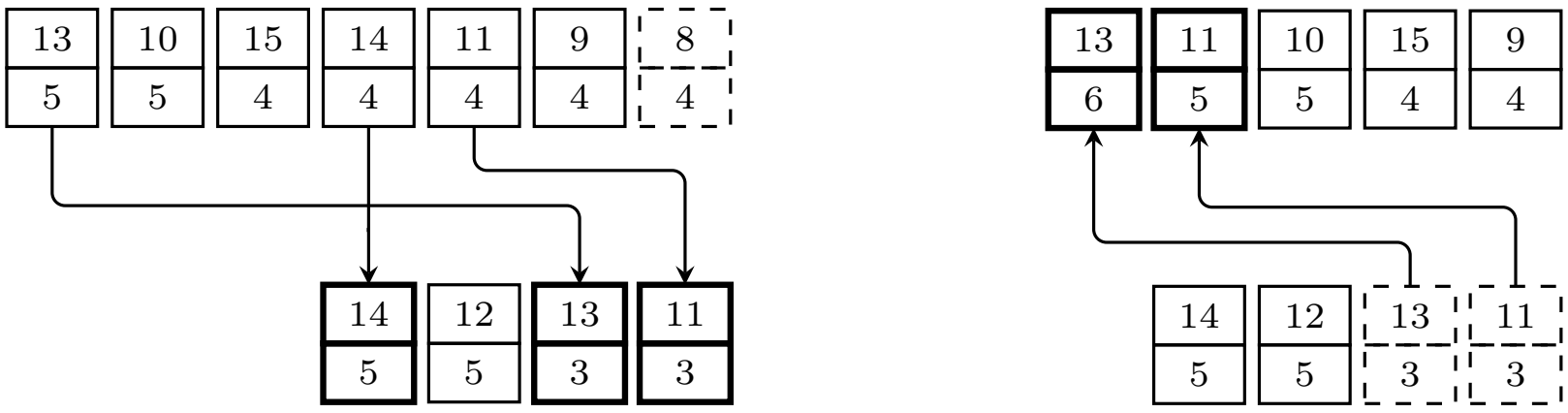
\begin{figure}[t]
\centering
\begin{minipage}[b]{0.56\linewidth}
\centering
\begin{tikzpicture}[
  cell/.style={draw,line width=0.6pt,minimum width=6.2mm,minimum height=4mm,inner sep=0pt,font=\scriptsize},
  pv/.style={cell,dashed},
  new/.style={cell,line width=1.2pt},
  mv/.style={->,>=stealth,line width=0.6pt,rounded corners=2.5pt}]
\node[cell] at (0.36,2.48) {13};
\node[cell] at (0.36,2.08) {5};
\node[cell] at (1.08,2.48) {10};
\node[cell] at (1.08,2.08) {5};
\node[cell] at (1.80,2.48) {15};
\node[cell] at (1.80,2.08) {4};
\node[cell] at (2.52,2.48) {14};
\node[cell] at (2.52,2.08) {4};
\node[cell] at (3.24,2.48) {11};
\node[cell] at (3.24,2.08) {4};
\node[cell] at (3.96,2.48) {9};
\node[cell] at (3.96,2.08) {4};
\node[pv] at (4.68,2.48) {8};
\node[pv] at (4.68,2.08) {4};
\node[new] at (2.52,0.60) {14};
\node[new] at (2.52,0.20) {5};
\node[cell] at (3.24,0.60) {12};
\node[cell] at (3.24,0.20) {5};
\node[new] at (3.96,0.60) {13};
\node[new] at (3.96,0.20) {3};
\node[new] at (4.68,0.60) {11};
\node[new] at (4.68,0.20) {3};
\draw[mv] (3.24,1.88) -- (3.24,1.58) -- (4.68,1.58) -- (4.68,0.80);
\draw[mv] (0.36,1.88) -- (0.36,1.34) -- (3.96,1.34) -- (3.96,0.80);
\draw[mv] (2.52,1.88) -- (2.52,1.10) -- (2.52,1.10) -- (2.52,0.80);
\end{tikzpicture}
\end{minipage}%
\begin{minipage}[b]{0.42\linewidth}
\centering
\begin{tikzpicture}[
  cell/.style={draw,line width=0.6pt,minimum width=6.2mm,minimum height=4mm,inner sep=0pt,font=\scriptsize},
  pv/.style={cell,dashed},
  new/.style={cell,line width=1.2pt},
  mv/.style={->,>=stealth,line width=0.6pt,rounded corners=2.5pt}]
\node[new] at (0.36,2.48) {13};
\node[new] at (0.36,2.08) {6};
\node[new] at (1.08,2.48) {11};
\node[new] at (1.08,2.08) {5};
\node[cell] at (1.80,2.48) {10};
\node[cell] at (1.80,2.08) {5};
\node[cell] at (2.52,2.48) {15};
\node[cell] at (2.52,2.08) {4};
\node[cell] at (3.24,2.48) {9};
\node[cell] at (3.24,2.08) {4};
\node[cell] at (1.08,0.60) {14};
\node[cell] at (1.08,0.20) {5};
\node[cell] at (1.80,0.60) {12};
\node[cell] at (1.80,0.20) {5};
\node[pv] at (2.52,0.60) {13};
\node[pv] at (2.52,0.20) {3};
\node[pv] at (3.24,0.60) {11};
\node[pv] at (3.24,0.20) {3};
\draw[mv] (2.52,0.80) -- (2.52,1.10) -- (0.36,1.10) -- (0.36,1.88);
\draw[mv] (3.24,0.80) -- (3.24,1.34) -- (1.08,1.34) -- (1.08,1.88);
\end{tikzpicture}
\end{minipage}
\caption{The degree (top) and deferred (bottom) queues during step $8$ of the deferred minimum degree algorithm run on $G$ (\cref{fig:graph}). Dashed entries are popped, and bold entries are inserted.}
\label{fig:queues}
\end{figure}

Every vertex $v$ is inserted into the deferred queue at the steps $x \in \{0\} \cup \Lx{\Fsup}{v}{v - 1}$ (\cref{lem:inserted}), and at step $v$ it is eliminated. The steps $0 \le y \le n$ with $\flx{\Fsup}{v}{y} = x$ form an interval $y \in [x, z)$, where $z$ is the successor of $x$ in $\{0\} \cup \Lx{\Fsup}{v}{v}$. The vertex $v$ is inserted into the degree queue at most once over this interval, at step $y = \tauxy{x}{b_v(x) - 1}$, and this occurs if and only if $b_v(x) \le \hxy{x}{z}$, i.e.\ $y < z$. Otherwise, $v$ remains in the deferred queue (\cref{cor:moved}). Thus, we may distinguish between two types of steps $x \in \{0\} \cup \Lx{\Fsup}{v}{v - 1}$, steps with $y < z$ and steps with $y \ge z$. We collect the first type in a set $Z_v = \{x \in \{0\} \cup \Lx{\Fsup}{v}{v - 1} : y < z\}$.

If $v$ is inserted into the degree queue at step $y < z$, then it is done so as part of a batch, the set of all vertices $w$ with $x \in Z_w$ and $b = b_v(x) = b_w(x)$. Every vertex in the batch is inserted into the deferred queue at step $x$ and the degree queue at step $y = \tauxy{x}{b - 1}$, so we may think of batches as discrete units indexed by pairs $(x, b)$. The set $Y_x = \{w : x \in Z_w\}$ contains every vertex in every batch inserted into the deferred queue at step $x$. The batches themselves are the nonempty intersections $Y_x \cap q_x^{-1}\{b\}$, where $q_x(v) = b_v(x)$.

When the batch $Y_x \cap q_x^{-1}\{b\}$ is inserted into the degree queue, the algorithm visits the set
\begin{equation}\label{eq:union}
\bigcup_{v \in Y_x \cap q_x^{-1}\{b\}} \Mx{\Fsup}{v}{x}
\end{equation}
of elements adjacent to some vertex in the batch (\cref{lem:newest}). Equivalently, this is the set of elements $u \in \Mr{}{x}$ with $b \in q_x(Y_x \cap \Nx{\Fsup}{u})$. Every element $t$ in the union \eqref{eq:union} is an element at step $\tauxy{x}{b - 1}$, so $b \le \hxy{x}{p^{\Fsup}_t}$, i.e.\ $\tauxy{x}{b - 1} < p^{\Fsup}_t$ (\cref{lem:roots}).

\begin{lemma}\label{lem:inserted}
Let the deferred minimum degree algorithm be run on a graph $G$ with $F = G^+$. A vertex $v$ is inserted into the deferred queue during step $x < v$ if and only if $x \in \{0\} \cup \Lx{\Fsup}{v}{v - 1}$.
\end{lemma}
\begin{proof}
At step $0$, every vertex is inserted into the deferred queue. At step $x \ge 1$, each neighbor $v \in \Nx{\Fsup}{x}[x] \Leftrightarrow x \in \Lx{\Fsup}{v}{v - 1}$ is inserted into the deferred queue.
\end{proof}

\begin{theorem}\label{cor:moved}\label{lem:batches}
Let the deferred minimum degree algorithm be run on a graph $G$ with $F = G^+$. A vertex $v$ is inserted into the degree queue at the end of step $x < v$ if and only if $\hxy{\flx{\Fsup}{v}{x}}{x} < b_v(x) \le \hxy{\flx{\Fsup}{v}{x}}{x + 1}$, i.e.\ $x = \tauxy{\flx{\Fsup}{v}{x}}{b_v(x) - 1}$.
\end{theorem}
\begin{proof}
Fix a vertex $v$ and step $x$. By \cref{lem:inserted}, $v$ was most recently inserted into the deferred queue at step $\flx{\Fsup}{v}{x}$, when it was given the lower bound $b_v(\flx{\Fsup}{v}{x}) = b_v(x)$. During a step $\flx{\Fsup}{v}{x} \le y \le x$, one of three things can happen. If $v$ is in the deferred queue before the loop at the end of step $y$ and $b_v(y) > |\Nx{\Fsup}{y + 1}[y]|$, then $v$ remains in the deferred queue. If $v$ is in the deferred queue before the loop at the end of step $y$ and $b_v(y) \le |\Nx{\Fsup}{y + 1}[y]|$, then $v$ is inserted into the degree queue. If $v$ is in the degree queue before the loop at the end of step $y$, then $v$ remains in the degree queue. Here $|\Nx{\Fsup}{y + 1}[y]|$ is the degree queue's minimum after the loop. It is at least $b_v(y)$ if $v$ is moved, since the loop removes priorities in nondecreasing order and degrees are at least their lower bounds. Since $b_v(x) = b_v(y)$, the vertex $v$ is inserted into the degree queue at the end of step $x$ if and only if $x$ is the first step $y \ge \flx{\Fsup}{v}{x}$ with $b_v(x) \le |\Nx{\Fsup}{y + 1}[y]|$, i.e.\ $x = \tauxy{\flx{\Fsup}{v}{x}}{b_v(x) - 1}$.
\end{proof}

\begin{figure}[t]
\centering
\begin{minipage}[b]{0.49\linewidth}
\centering
\begin{tikzpicture}[
  vx/.style={circle,draw,fill=white,line width=0.6pt,inner sep=0pt,minimum size=4.6mm,font=\scriptsize},
  str/.style={st},
  bd/.style={circle,draw,fill=white,line width=1.2pt,inner sep=0pt,minimum size=4.6mm,font=\scriptsize},
  bdr/.style={bd,fill=black!18},
  ge/.style={line width=0.6pt},
  st/.style={line width=1.2pt}]

\useasboundingbox (-0.30,-2.55) rectangle (4.67,0.38);
\draw[ge] (3.28,-1.09) to (4.37,-1.09);
\draw[ge] (3.28,-1.09) to (2.18,-1.09);
\draw[ge] (4.37,-1.09) to[bend right=32] (2.18,-1.09);
\draw[ge] (4.37,-1.09) to[bend left=22] (0.00,-1.09);
\draw[ge] (2.18,-2.18) to (2.18,-1.09);
\draw[ge] (2.18,-1.09) to[bend right=32] (0.00,-1.09);
\draw[ge] (2.18,-1.09) to (1.09,-1.09);
\draw[ge] (0.00,-1.09) to (1.09,-1.09);
\draw[str] (3.28,-1.09) to (2.18,-2.18);
\draw[str] (4.37,-1.09) to (2.18,-2.18);
\draw[st] (2.18,-2.18) to (0.00,-1.09);
\draw[st] (2.18,-2.18) to (1.09,-1.09);
\node[bdr] at (3.28,-1.09) {10};
\node[bdr] at (4.37,-1.09) {11};
\node[bdr] at (2.18,-2.18) {12};
\node[vx] at (2.18,-1.09) {13};
\node[bd] at (0.00,-1.09) {14};
\node[bd] at (1.09,-1.09) {15};
\end{tikzpicture}
\end{minipage}%
\begin{minipage}[b]{0.49\linewidth}
\centering
\begin{tikzpicture}[
  vx/.style={circle,draw,fill=white,line width=0.6pt,inner sep=0pt,minimum size=4.6mm,font=\scriptsize},
  str/.style={st},
  bd/.style={circle,draw,fill=white,line width=1.2pt,inner sep=0pt,minimum size=4.6mm,font=\scriptsize},
  bdr/.style={bd,fill=black!18},
  ge/.style={line width=0.6pt},
  st/.style={line width=1.2pt}]

\useasboundingbox (-0.30,-2.55) rectangle (4.67,0.38);
\draw[ge] (2.18,0.00) to (4.37,-1.09);
\draw[ge] (2.18,0.00) to (2.18,-1.09);
\draw[ge] (2.18,0.00) to (0.00,-1.09);
\draw[ge] (3.28,-1.09) to (4.37,-1.09);
\draw[ge] (3.28,-1.09) to (2.18,-2.18);
\draw[ge] (3.28,-1.09) to (2.18,-1.09);
\draw[ge] (2.18,-2.18) to (2.18,-1.09);
\draw[ge] (2.18,-2.18) to (1.09,-1.09);
\draw[ge] (2.18,-1.09) to (1.09,-1.09);
\draw[ge] (0.00,-1.09) to (1.09,-1.09);
\draw[st] (1.09,-2.18) to (2.18,-2.18);
\draw[st] (1.09,-2.18) to (0.00,-1.09);
\draw[st] (1.09,-2.18) to (1.09,-1.09);
\draw[str] (4.37,-2.18) to (3.28,-1.09);
\draw[str] (4.37,-2.18) to (4.37,-1.09);
\draw[str] (4.37,-2.18) to (2.18,-2.18);
\node[vx] at (1.09,-2.18) {7};
\node[vx] at (2.18,0.00) {8};
\node[vx] at (4.37,-2.18) {9};
\node[bdr] at (3.28,-1.09) {10};
\node[bdr] at (4.37,-1.09) {11};
\node[bdr] at (2.18,-2.18) {12};
\node[vx] at (2.18,-1.09) {13};
\node[bd] at (0.00,-1.09) {14};
\node[bd] at (1.09,-1.09) {15};
\end{tikzpicture}
\end{minipage}
\caption{The elimination graph of $\Eg{9}$ and the quotient graph $\Qg{9}$. The lower bound $\Nx{\Fsup}{9}[9] \cup \Nx{\Fsup}{7}[9] = \{10, 11, 12, 14, 15\}$ is in bold, and MDOL's bound $\Nx{\Fsup}{9}[9] = \{10, 11, 12\}$ is shaded. Both bounds omit the vertex $13$.}
\label{fig:bounds}
\end{figure}
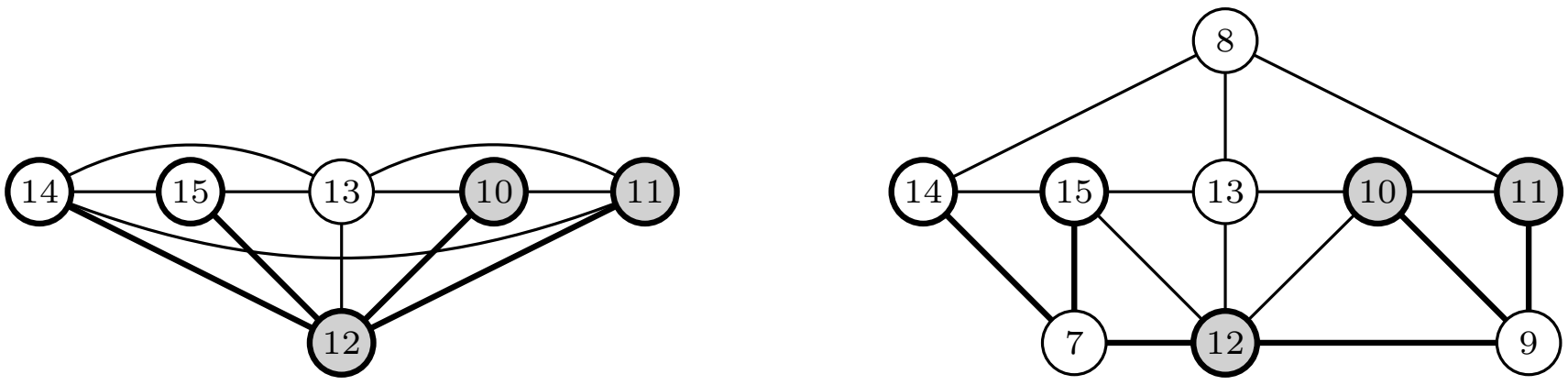

\subsection{Lower bounds}\label{sec:bounds}

For all vertices $v$, numbers $x < v$, and elements $t \in \Mx{\Fsup}{v}{x}$, we have $\Nx{\Fsup}{t}[x] \subseteq \Nx{E}{v}[x, x]$ by \eqref{eq:reach}. This holds in particular for $u = \flx{\Fsup}{v}{x}$, which is in $\Mx{\Fsup}{v}{x}$ if it is nonempty (\cref{cor:newest}). Hence the function
\begin{equation}\label{eq:lbound}
\lfun{v}{x} = \bigvee_{t \in \Mx{\Fsup}{v}{x}} |\Nx{\Fsup}{u}[x] \cup \Nx{\Fsup}{t}[x]|,
\end{equation}
with the convention $\bigvee \emptyset = 1$, is a lower bound on the degree $|\Nx{E}{v}[x, x]|$, and we can use $b_v(x) = \lfun{v}{x}$ for the deferred minimum degree algorithm. This choice differs slightly from the lower bound used by MDOL, which lacks the union:
\[
\bigvee_{t \in \Mx{\Fsup}{v}{x}} |\Nx{\Fsup}{t}[x]|.
\]
MDOL compares this number to the previous priority of $v$ minus one (its degree, if $v$ was in the degree queue, and its lower bound otherwise), taking the larger of the two. This optimization is correct, because the degree of a vertex can fall by at most one between successive lower bound computations. We discuss its effect on our own algorithm in \cref{sec:priorities}. \Cref{lem:linv} shows that $\ell^{\Fsup}_v$ factors through $\flx{\Fsup}{v}{\cdot}$.

\begin{lemma}\label{lem:linv}
Let $F$ be a filled graph. For all vertices $v$ and numbers $x < v$, we have $\lfun{v}{\flx{\Fsup}{v}{x}} = \lfun{v}{x}$, and $\lfun{v}{0} = 1$.
\end{lemma}
\begin{proof}
We have $\flx{\Fsup}{v}{\flx{\Fsup}{v}{x}} = \flx{\Fsup}{v}{x}$, and $\Nx{\Fsup}{t}[\flx{\Fsup}{v}{x}] = \Nx{\Fsup}{t}[x]$ (\cref{cor:push,lem:down}) for all $t \in \Mx{\Fsup}{v}{\flx{\Fsup}{v}{x}} = \Mx{\Fsup}{v}{x}$ (\cref{lem:newest}). This set contains $\flx{\Fsup}{v}{x}$ whenever it is nonempty (\cref{cor:newest}), so $\lfun{v}{\flx{\Fsup}{v}{x}} = \lfun{v}{x}$. Finally, $\Mx{\Fsup}{v}{0}$ is empty, so $\lfun{v}{0} = 1$.
\end{proof}

\subsection{Deferred minimum degree}\label{sec:scheme}

The deferred minimum degree algorithm can be implemented to run in $O(nm)$ time and $O(m + n)$ space (\cref{thm:cost}) using the lower bound $b_v(x) = \lfun{v}{x}$. The time bound relies on computing lower bounds and degrees of vertices in the following way.

\begin{algorithm}[t]
\caption{Insert vertices into the deferred queue at step $x$.}
\label{alg:deferred}
\begin{algorithmic}[1]
\Procedure{UpdateDeferredQueue}{$x$}
  \For{$v \in \Nx{Q}{x}[x]$ and $t \in \Mx{Q}{v}{x}$}
    \State $c_t \gets |\Nx{\Fsup}{t}[t - 1]| - 1$ \Comment{recorded at step $t$}
  \EndFor
  \For{$v \in \Nx{Q}{x}[x]$ and $t \in \Mx{Q}{v}{x}$}
    \State $c_t \gets c_t - 1$
  \EndFor
  \For{$v \in \Nx{Q}{x}[x]$}
    \State $b_v(x) \gets |\Nx{Q}{x}[x]| + \bigvee_{t \in \Mx{Q}{v}{x}} c_t$
    \State delete $v$ from its queue
    \State insert $v$ into the deferred queue with priority $b_v(x)$
  \EndFor
\EndProcedure
\end{algorithmic}
\end{algorithm}

At step $x \ge 1$, compute the lower bound $\lfun{v}{x}$ of each neighbor $v \in \Nx{Q}{x}[x] = \Nx{\Fsup}{x}[x]$ using \cref{alg:deferred}. Since $x < v$ and $x = \flx{\Fsup}{v}{x}$,
\begin{align*}
\lfun{v}{x} &= \bigvee_{t \in \Mx{\Fsup}{v}{x}} |\Nx{\Fsup}{t}[x] \cup \Nx{\Fsup}{x}[x]| \\
&= |\Nx{\Fsup}{x}[x]| + \bigvee_{t \in \Mx{\Fsup}{v}{x}} |\Nx{\Fsup}{t}[x] \setminus \Nx{\Fsup}{x}[x]|.
\end{align*}
For all vertices $t \in \Mx{Q}{v}{x} = \Mx{\Fsup}{v}{x}$, the degree $|\Nx{\Fsup}{t}[t - 1]| = |\Nx{Q}{t}[x]| + 1 = |\Nx{\Fsup}{t}[x]| + 1$ was recorded at step $t$, including the degree $|\Nx{Q}{x}[x]| + 1$. Compute the sizes $|\Nx{Q}{t}[x] \setminus \Nx{Q}{x}[x]| = |\Nx{\Fsup}{t}[x] \setminus \Nx{\Fsup}{x}[x]|$ with a counter $c_t$, initialized to $|\Nx{Q}{t}[x]|$. Then, for all neighbors $v \in \Nx{Q}{x}[x]$ and $t \in \Mx{Q}{v}{x}$, decrement $c_t$ by $1$. At the end of the loop, $c_t$ stores $|\Nx{Q}{t}[x] \setminus \Nx{Q}{x}[x]|$. Finally, for all neighbors $v \in \Nx{Q}{x}[x]$, visit each $t \in \Mx{Q}{v}{x}$ to compute the lower bound $\lfun{v}{x}$.

\begin{algorithm}[t]
\caption{Insert vertices into the degree queue at step $x$.}
\label{alg:degree}
\begin{algorithmic}[1]
\Procedure{UpdateDegreeQueue}{$x$}
  \While{the deferred queue's minimum $b$ is at most the degree queue's}
    \State delete every vertex with priority $b$ from the deferred queue
    \ForAll{batches $W$, indexed by $(u, b)$}
      \State \Call{InsertBatch}{$W, u, x$}
    \EndFor
  \EndWhile
\EndProcedure
\Statex
\Procedure{InsertBatch}{$W, u, x$}
  \For{$v \in W$}
    \State $\Delta_v \gets \Nx{Q}{v}[x] \setminus \Nx{Q}{u}[x]$
  \EndFor
  \For{$t \in \bigcup_{v \in W} \Mx{Q}{v}{x}$} \Comment{the union \eqref{eq:union}}
    \State $\Delta_t \gets \Nx{Q}{t}[x] \setminus \Nx{Q}{u}[x]$
  \EndFor
  \For{$v \in W$}
    \State $d_v \gets \bigl|\Delta_v \cup \bigcup_{t \in \Mx{Q}{v}{x}} \Delta_t\bigr| + |\Nx{Q}{u}[x]|$ \Comment{$= |\Nx{E}{v}[x, x]|$}
    \State insert $v$ into the degree queue with priority $d_v$
  \EndFor
\EndProcedure
\end{algorithmic}
\end{algorithm}

{\sloppy At the end of step $x \ge 1$, when removing vertices from the deferred queue, compute their degrees $|\Nx{E}{v}[x, x]|$ using \cref{alg:degree}. Partition the vertices into batches $W$, indexed by their greatest neighboring element $u = \bigvee \Mx{Q}{v}{x} = \bigvee \Mx{\Fsup}{v}{x} = \flx{\Fsup}{v}{x}$ (\cref{cor:newest}) and priority $b$. If $v$ has no neighboring element, then $u = 0$ and $\Nx{Q}{0}[x] = \Nx{\Fsup}{0}[x] = \emptyset$. For all vertices $v \in W$, we have
\begin{align*}
|\Nx{E}{v}[x, x]| &= \Bigl| \Nx{G}{v}[x] \cup \bigcup_{t \in \Mx{\Fsup}{v}{x}} \Nx{\Fsup}{t}[x] \Bigr| \\
&= \Bigl| (\Nx{G}{v}[x] \setminus \Nx{\Fsup}{u}[x]) \cup \bigcup_{t \in \Mx{\Fsup}{v}{x}} (\Nx{\Fsup}{t}[x] \setminus \Nx{\Fsup}{u}[x]) \Bigr| + |\Nx{\Fsup}{u}[x]|
\end{align*}
by \eqref{eq:reach}. For all $v \in W$, compute the difference $\Nx{Q}{v}[x] \setminus \Nx{Q}{u}[x] = \Nx{G}{v}[x] \setminus \Nx{\Fsup}{u}[x]$, and for all $t \in \bigcup_{v \in W} \Mx{Q}{v}{x}$, compute the difference $\Nx{Q}{t}[x] \setminus \Nx{Q}{u}[x] = \Nx{\Fsup}{t}[x] \setminus \Nx{\Fsup}{u}[x]$. Finally, for all $v \in W$, visit each $t \in \Mx{Q}{v}{x}$ to compute the degree $|\Nx{E}{v}[x, x]|$ using the stored differences and the recorded degree $|\Nx{\Fsup}{u}[u - 1]| = |\Nx{Q}{u}[x]| + 1 = |\Nx{\Fsup}{u}[x]| + 1$.\par}

\needspace{6\baselineskip}
\section{Cost}\label{sec:analysis}

In this section, we prove the main result of the paper: the deferred minimum degree algorithm takes $O(nm)$ time and $O(m + n)$ space, with an output-sensitive time bound of $O(\Delta m^+)$. Throughout, we assume that the lower bounds $b_v$ satisfy $\lfun{v}{x} \le b_v(x)$. We also assume that, at every step $x$, the bounds $b_v(x)$ of the neighbors $v \in \Nx{\Fsup}{x}[x]$ can be computed within a constant factor of the time needed to compute $\lfun{v}{x}$. We write $n$ and $m$ for the number of vertices and edges in $G$, $m^+$ for the number of edges in $F = G^+$, and $\Delta$ for the maximum degree of $G$. If $G$ has no isolated vertices, then the time bounds in \cref{thm:cost} are $O(nm)$ and $O(\Delta m^+)$.

\begin{theorem}\label{thm:cost}
Let the deferred minimum degree algorithm be run on a graph $G$ with $F = G^+$. It runs in $O(m + n)$ space and in $O(n + nm)$ and $O(n + \Delta m^+)$ time.
\end{theorem}

\subsection{Space and time}\label{sec:costs}

The deferred minimum degree algorithm holds a single graph $Q$, equal to $\Qg{x - 1}$ at the start of step $x$ and $\Qg{x}$ at the end. We store the neighborhoods of $Q$ in \emph{lists}, which together take $O(m + n)$ space (\cref{thm:quotsize}). When computing the degrees of a batch of vertices, the algorithm holds differences of the form $\Nx{Q}{t}[x] \setminus \Nx{Q}{u}[x]$, which, being subsets of distinct neighborhoods, take $O(m + n)$ space as well. We store the degree and deferred queues as bucket queues, which take $O(n)$ space, since their priorities are integers between $0$ and $n$. The other arrays needed by the algorithm are indexed by vertices and take $O(n)$ space as well, so the algorithm takes $O(m + n)$ space.

As in AMD \cite{ADD96}, we store the lists of $Q$ in an oversized array with at least $m + n$ extra slots. At step $x$ of the algorithm, we write the closed higher neighborhood $\Nx{\Fsup}{x}[x - 1]$ to a new list at the end of the array, which is compacted when it fills. The new lists total $\sum_{x = 1}^{n} |\Nx{\Fsup}{x}[x - 1]| = n + m^+$ entries, so writing them takes $O(n + m^+)$ time. Each compaction takes $O(m + n)$ time and follows at least $m + n$ writes, so the compactions take $O(1)$ time per write and $O(n + m^+)$ time in all. At step $x$, we insert or delete vertices from each queue. The total number of insertions is $O(n + m^+)$, since each vertex $v$ is inserted into the deferred queue $|\Lx{\Fsup}{v}{v}|$ times (\cref{lem:inserted}) and into the degree queue at most $|\Lx{\Fsup}{v}{v}|$ times (\cref{lem:batches}). The total number of deletions is no greater, since every deleted vertex was previously inserted. We maintain one pointer to the least nonempty bucket of either queue, lowered by insertions and raised when the minimum is sought. It starts step $x$ at $|\Nx{\Fsup}{x}[x - 1]|$, and priorities inserted at step $x$ are at least $|\Nx{\Fsup}{x}[x - 1]| - 1$, so it drops by at most one per step. Since it stays between $0$ and $n$, it moves $O(n)$ times in all. Every other operation takes $O(1)$ time per step or per list entry read, so the algorithm takes $O(n + m^+ + R)$ time, where $R = R_0 + R_1 + R_2 + R_3$ is the number of list entries read during a run. Since $n + m^+ \le n + nm$ and $n + m^+ \le n + \Delta m^+$, this is $O(n + nm + R)$ and $O(n + \Delta m^+ + R)$.

At step $x$, we insert some vertices $v$ into the degree queue, reading their lists $\Nx{Q}{v}$. If $x > 0$, we compute the set $\Nx{\Fsup}{x}[x - 1]$ using \eqref{eq:reach}, reading its list $\Nx{Q}{x}$ as well as the list $\Nx{Q}{t}$ of each element $t$ in $\Mx{\Fsup}{x}{x - 1}$. We also insert each neighbor $w \in \Nx{\Fsup}{x}[x]$ into the deferred queue and compute its lower bound $b_w(x)$, reading its list $\Nx{Q}{w}$. Since $|\Nx{Q}{t}| = |\Nx{\Fsup}{t}[t - 1]|$ and $|\Nx{Q}{w}| \le |\Nx{G}{w}|$ (\cref{thm:quotsize}), these reads total
\[
R_0(x) = O\Bigl(\sum_{t \in \Mx{\Fsup}{x}{x - 1}} |\Nx{\Fsup}{t}[t - 1]| + \sum_{w \in \Nx{\Fsup}{x}[x - 1]} |\Nx{G}{w}| + \sum_v |\Nx{G}{v}|\Bigr),
\]
where $v$ ranges over the vertices inserted into the degree queue. The first two terms are absent at $x = 0$. Summing over steps, the first term totals at most $\sum_{t = 1}^{n} |\Nx{\Fsup}{t}[t - 1]| = n + m^+$, since each vertex $t$ lies in $\Mx{\Fsup}{x}{x - 1}$ for at most one $x$ (\cref{lem:children}). The second term totals $\sum_{w = 1}^{n} |\Nx{G}{w}|\, |\Lx{\Fsup}{w}{w}|$, since $w \in \Nx{\Fsup}{x}[x - 1] \Leftrightarrow x \in \Lx{\Fsup}{w}{w}$. The third term totals at most $\sum_{v = 1}^{n} |\Nx{G}{v}|\, |\Lx{\Fsup}{v}{v}|$ as well, since each vertex $v$ is inserted into the degree queue at most once per distinct value of $\flx{\Fsup}{v}{x}$ (\cref{lem:batches}), which lies in $\{0\} \cup \Lx{\Fsup}{v}{v - 1}$. Since $n + m^+ = \sum_{v = 1}^{n} |\Lx{\Fsup}{v}{v}| \le \sum_{v = 1}^{n} |\Nx{G}{v}|\, |\Lx{\Fsup}{v}{v}|$, we have
\[
R_0 = \sum_{x = 0}^{n} R_0(x) = O\Bigl(\sum_{v = 1}^{n} |\Nx{G}{v}|\, |\Lx{\Fsup}{v}{v}|\Bigr).
\]
The sum splits as
\[
\sum_{v = 1}^{n} |\Nx{G}{v}|\, |\Lx{\Fsup}{v}{v}| = n + m^+ + \sum_{v = 1}^{n} \bigl(|\Nx{G}{v}| - 1\bigr)\, |\Lx{\Fsup}{v}{v}|,
\]
and the last term is bounded by both $2nm$ and $2m + \Delta m^+$. Hence, $R_0 = O(n + nm)$ and $R_0 = O(n + \Delta m^+)$.

At the end of step $x$, we compute in two passes the degrees of each batch $Y_u \cap q_u^{-1}\{b\}$ with $\tauxy{u}{b - 1} = x$. First, for all elements $t$ in \eqref{eq:union}, we read the list $\Nx{Q}{t}$ to compute the difference $\Nx{\Fsup}{t}[x] \setminus \Nx{\Fsup}{u}[x] = \Nx{\Fsup}{t}[t] \setminus \Nx{\Fsup}{u}[u]$. Second, for all $v \in Y_u \cap q_u^{-1}\{b\}$ and $t \in \Mx{\Fsup}{v}{x} = \Mx{\Fsup}{v}{u}$, we read the difference $\Nx{\Fsup}{t}[t] \setminus \Nx{\Fsup}{u}[u]$. The second pass reads
\[
R_1(x) = \sum_{u = 0}^{n} \sum_{b \,:\, \tauxy{u}{b - 1} = x} \sum_{v \in Y_u \cap q_u^{-1}\{b\}} \sum_{t \in \Mx{\Fsup}{v}{u}} |\Nx{\Fsup}{t}[t] \setminus \Nx{\Fsup}{u}[u]|
\]
entries. Summing over steps, we have
\[
R_1 = \sum_{x = 0}^{n} R_1(x) = \sum_{u = 0}^{n} \sum_{v \in Y_u} \sum_{t \in \Mx{\Fsup}{v}{u}} |\Nx{\Fsup}{t}[t] \setminus \Nx{\Fsup}{u}[u]|.
\]
The first pass reads the list $\Nx{Q}{t}$ of each element $t$ in \eqref{eq:union}. $\Nx{Q}{t}$ is a disjoint union
\[
\Nx{Q}{t} = \{t\} \sqcup \bigl(\Nx{\Fsup}{t}[t] \setminus \Nx{\Fsup}{u}[u]\bigr) \sqcup \bigl(\Nx{\Fsup}{t}[t] \cap \Nx{\Fsup}{u}[u]\bigr),
\]
so the first pass reads $R_2(x) + R_3(x)$ entries, where
\begin{align*}
R_2(x) &= \sum_{u = 0}^{n} \sum_{b \,:\, \tauxy{u}{b - 1} = x} \sum_t \bigl(1 + |\Nx{\Fsup}{t}[t] \setminus \Nx{\Fsup}{u}[u]|\bigr), \\
R_3(x) &= \sum_{u = 0}^{n} \sum_{b \,:\, \tauxy{u}{b - 1} = x} \sum_t |\Nx{\Fsup}{t}[t] \cap \Nx{\Fsup}{u}[u]|.
\end{align*}
In both sums, $t$ ranges over the union in \eqref{eq:union}. Summing over steps, we have
\begin{align*}
R_2 &= \sum_{x = 0}^{n} R_2(x) = \sum_{u = 0}^{n} \sum_{t \in \Mr{}{u}} |q_u(Y_u \cap \Nx{\Fsup}{t})| \bigl(1 + |\Nx{\Fsup}{t}[t] \setminus \Nx{\Fsup}{u}[u]|\bigr), \\
R_3 &= \sum_{x = 0}^{n} R_3(x) = \sum_{u = 0}^{n} \sum_{t \in \Mr{}{u}} |q_u(Y_u \cap \Nx{\Fsup}{t})|\, |\Nx{\Fsup}{t}[t] \cap \Nx{\Fsup}{u}[u]|.
\end{align*}
In \cref{sec:static}, we introduce a quantity $T$ and bound it. We bound $R_1$ and $R_2$ by $T$ in \cref{sec:other} and $R_3$ by $T$ in \cref{sec:counting}.

\subsection{\texorpdfstring{Bounding $T$}{Bounding T}}\label{sec:static}

Let $T$ be the sum
\begin{equation}\label{eq:T}
T = \sum_{v = 1}^{n} \ \sum_{u < u'} |\Mx{\Fsup}{v}{u}|\, \bigl(1 + \hxy{u}{u'} - |\Nx{\Fsup}{u}[u]|\bigr),
\end{equation}
where $u < u'$ ranges over the consecutive neighbors in $\Lx{\Fsup}{v}{v}$. Since $F$ is degeneracy ordered, the difference $\hxy{u}{u'} - |\Nx{\Fsup}{u}[u]|$ is always nonnegative. The factor $|\Mx{\Fsup}{v}{u}|$ in $T$ counts the elements $t \in \Mr{}{u}$ with $v \in \Nx{\Fsup}{t}[t]$, so we may write $T$ as
\begin{equation}\label{eq:Tpairs}
T = \sum_{t = 1}^{n} \ \sum_{z \in \Nx{\Fsup}{t}[t]} \ \sum_{u < u'} \bigl(1 + \hxy{u}{u'} - |\Nx{\Fsup}{u}[u]|\bigr),
\end{equation}
where $u < u'$ ranges over consecutive vertices in $\Lx{\Fsup}{z}{z}$ with $t \in \Mr{}{u}$. For all $0 \le u \le n$, $t \in \Mr{}{u}$ if and only if $t \le u < p_t$ (\cref{lem:roots}). The set $\Lx{\Fsup}{z}{z}$ contains $t$ and, since $F$ is filled, $p_t$ as well, so the pairs $u < u'$ in \eqref{eq:Tpairs} are the pairs $(u_{j - 1}, u_j)$ of vertices $t = u_0 < \dots < u_k = p_t$ in the intersection $\Lx{\Fsup}{z}{z} \cap [t, p_t]$.

By \cref{cor:window} with $v = z$ and $x = u' - 1$, each term of \eqref{eq:Tpairs} splits into a part at the step $u$ and a part at each step $u < y < u'$:
\[
1 + \hxy{u}{u'} - |\Nx{\Fsup}{u}[u]| = \bigl(1 + |\Nx{\Fsup}{u + 1}[u]| - |\Nx{\Fsup}{u}[u]|\bigr) + \sum_{u < y < u'} \bigl(\hxy{0}{y + 1} - \hxy{0}{y}\bigr).
\]
The intervals $[u_{j - 1}, u_j)$ partition $[t, p_t)$, so collecting the parts by step gives
\begin{equation}\label{eq:Tsteps}
T = \sum_{y = 1}^{n - 1} \Bigl( a(y) \bigl(1 + |\Nx{\Fsup}{y + 1}[y]| - |\Nx{\Fsup}{y}[y]|\bigr) + o(y) \bigl(\hxy{0}{y + 1} - \hxy{0}{y}\bigr) \Bigr),
\end{equation}
where $a(y)$ is the number of pairs $(t, z)$ with $t \le y < p_t$, $z \in \Nx{\Fsup}{t}[t]$, and $y \in \Lx{\Fsup}{z}{z}$, and $o(y)$ is the number of the other pairs with $t \le y < p_t$ and $z \in \Nx{\Fsup}{t}[t]$.

\begin{theorem}\label{thm:Tbound}
Let $G$ be a graph such that $F = G^+$ is degeneracy ordered. Then $T \le 2(n - 1)m$ and $T \le 4\Delta m^+$.
\end{theorem}
\begin{proof}
We bound $a(y)$ and $o(y)$ in \eqref{eq:Tsteps}. The pairs $(t, z)$ with $t \le y < p_t$ and $z \in \Nx{\Fsup}{t}[t]$ are the edges of $\Qg{y}$ between an element $t \in \Mr{}{y}$ and a variable $z$ (\cref{lem:roots}), so $a(y) + o(y) \le m$, and each variable $z$ lies in at most $|\Mx{Q}{z}{y}| \le |\Nx{G}{z}| - 1 \le \Delta$ of them (\cref{thm:quotsize}). The pairs counted by $a(y)$ have $z \in \Nx{\Fsup}{y}[y]$, so $a(y) \le \Delta |\Nx{\Fsup}{y}[y]|$ and $o(y) \le \Delta (n - y)$.

For the first bound, we have $\hxy{0}{y + 1} - \hxy{0}{y} \le 1 + |\Nx{\Fsup}{y + 1}[y]| - |\Nx{\Fsup}{y}[y]|$: if the left side is positive, then $\hxy{0}{y + 1} = |\Nx{\Fsup}{y + 1}[y]|$ and $\hxy{0}{y} \ge |\Nx{\Fsup}{y}[y - 1]| = |\Nx{\Fsup}{y}[y]| + 1$, and otherwise the right side is positive by \cref{lem:nonexp}. Hence,
\[
T \le m \sum_{y = 1}^{n - 1} \bigl(|\Nx{\Fsup}{y + 1}[y + 1]| - |\Nx{\Fsup}{y}[y]| + 2\bigr) = m \bigl(2(n - 1) - |\Nx{\Fsup}{1}[1]|\bigr) \le 2(n - 1)m.
\]
For the second bound, write $a_y = |\Nx{\Fsup}{y}[y]|$, so that $a_1 + \dots + a_n = m^+$ and $a_n = 0$. Since $a_y (a_{y + 1} - a_y) \le (a_{y + 1}^2 - a_y^2)/2$, the terms with $a(y)$ total at most
\[
\Delta \sum_{y = 1}^{n - 1} a_y (a_{y + 1} - a_y + 2) \le \Delta \sum_{y = 1}^{n - 1} \Bigl(2 a_y + \frac{a_{y + 1}^2 - a_y^2}{2}\Bigr) \le 2\Delta m^+.
\]
Since $\hxy{0}{1} \ge 1$, the terms with $o(y)$ total at most
\begin{align*}
\Delta \sum_{y = 1}^{n - 1} \bigl(\hxy{0}{y + 1} - \hxy{0}{y}\bigr)(n - y) &= \Delta \sum_{z = 2}^{n} \bigl(\hxy{0}{z} - \hxy{0}{1}\bigr) \\
&\le \Delta \sum_{z = 1}^{n} \bigl(|\Nx{\Fsup}{z}| - 1\bigr) = 2\Delta m^+
\end{align*}
by \cref{lem:core}.
\end{proof}

\subsection{\texorpdfstring{Bounding $R_1$ and $R_2$}{Bounding R1 and R2}}\label{sec:other}

Let $v$ be a vertex, let $u \in \{0\} \cup \Lx{\Fsup}{v}{v - 1}$, and let $u'$ be its successor in $\Lx{\Fsup}{v}{v}$. By \cref{sec:events}, we have $v \in Y_u$ if and only if $q_u(v) \le \hxy{u}{u'}$. If $v \in Y_u$ and $t \in \Mx{\Fsup}{v}{u}$, then
\begin{equation}\label{eq:pair}
|\Nx{\Fsup}{u}[u] \cup \Nx{\Fsup}{t}[t]| \le \lfun{v}{u} \le q_u(v) \le \hxy{u}{u'},
\end{equation}
where the first inequality comes from the definition of $\ell^{\Fsup}_v$, since $\Nx{\Fsup}{t}[u] = \Nx{\Fsup}{t}[t]$, and the second from the assumption that $\ell^{\Fsup}_v$ minorizes $b_v$.
The terms of $R_1$ with $u = 0$ vanish, since $\Mr{}{0}$ is empty. For all $1 \le u \le n$ and $v \in Y_u$, we have $u \in \Lx{\Fsup}{v}{v - 1}$. Writing $u'$ for the successor of $u$ in $\Lx{\Fsup}{v}{v}$, we have
\[
|\Nx{\Fsup}{t}[t] \setminus \Nx{\Fsup}{u}[u]| = |\Nx{\Fsup}{u}[u] \cup \Nx{\Fsup}{t}[t]| - |\Nx{\Fsup}{u}[u]| \le \hxy{u}{u'} - |\Nx{\Fsup}{u}[u]|
\]
by \eqref{eq:pair} for all $t \in \Mx{\Fsup}{v}{u}$. Substituting $\hxy{u}{u'} - |\Nx{\Fsup}{u}[u]|$ and $\Nx{\Fsup}{u}[u]$ for $|\Nx{\Fsup}{t}[t] \setminus \Nx{\Fsup}{u}[u]|$ and $Y_u$ in the expression for $R_1$ gives $R_1 \le T$.
For all $0 \le u \le n$ and $t \in \Mr{}{u}$, we have $|q_u(Y_u \cap \Nx{\Fsup}{t})| \le |Y_u \cap \Nx{\Fsup}{t}|$, since the image of a set is no larger than the set itself. Hence,
\begin{align*}
R_2 &\le \sum_{u = 0}^{n} \sum_{t \in \Mr{}{u}} |Y_u \cap \Nx{\Fsup}{t}|\, \bigl(1 + |\Nx{\Fsup}{t}[t] \setminus \Nx{\Fsup}{u}[u]|\bigr) \\
&= \sum_{u = 0}^{n} \sum_{v \in Y_u} \sum_{t \in \Mx{\Fsup}{v}{u}} \bigl(1 + |\Nx{\Fsup}{t}[t] \setminus \Nx{\Fsup}{u}[u]|\bigr),
\end{align*}
where the second line holds because $t \in \Mx{\Fsup}{v}{u}$ if and only if $t \in \Mr{}{u}$ and $v \in \Nx{\Fsup}{t}[t]$. Substituting $1 + \hxy{u}{u'} - |\Nx{\Fsup}{u}[u]|$ and $\Nx{\Fsup}{u}[u]$ for $1 + |\Nx{\Fsup}{t}[t] \setminus \Nx{\Fsup}{u}[u]|$ and $Y_u$ gives $R_2 \le T$.

\subsection{\texorpdfstring{Bounding $R_3$}{Bounding R3}}\label{sec:counting}

The factor $|\Nx{\Fsup}{t}[t] \cap \Nx{\Fsup}{u}[u]|$ in $R_3$ counts the vertices $z \in \Nx{\Fsup}{t}[t]$ with $u \in \Lx{\Fsup}{z}{z - 1}$. So
\[
R_3 = \sum_{t = 1}^{n} \ \sum_{z \in \Nx{\Fsup}{t}[t]} \ \sum_{u < u'} |q_u(Y_u \cap \Nx{\Fsup}{t})|,
\]
where $u < u'$ ranges over consecutive vertices in $\Lx{\Fsup}{z}{z}$ with $t \in \Mr{}{u}$. Comparing with \eqref{eq:Tpairs}, we will bound $R_3 \le T$ by showing that
\begin{equation}\label{eq:count}
\sum_{u < u'} |q_u(Y_u \cap \Nx{\Fsup}{t})| \le \sum_{u < u'} \bigl(1 + \hxy{u}{u'} - |\Nx{\Fsup}{u}[u]|\bigr)
\end{equation}
for every vertex $t$ and neighbor $z \in \Nx{\Fsup}{t}[t]$.

Fix a vertex $t$ and neighbor $z \in \Nx{\Fsup}{t}[t]$, and let $t = u_0 < \dots < u_k = p_t$ be as in \cref{sec:static}.

In the first pass of \cref{sec:costs}, the batch $Y_u \cap q_u^{-1}\{b\}$ reads the list of each element $t$ in the union \eqref{eq:union}, that is, each $t \in \Mr{}{u}$ with $b \in q_u(Y_u \cap \Nx{\Fsup}{t})$. So $|q_u(Y_u \cap \Nx{\Fsup}{t})|$ is the number of batches with first index $u$ that read the list of $t$, and the left side of \eqref{eq:count} counts these batches for $u = u_0, \dots, u_{k - 1}$. By \cref{sec:events}, such a batch is in the deferred queue at the start of a step $x$ if and only if $u < x \le \tauxy{u}{b - 1}$.

Every batch $(u, b)$ that reads the list of $t$ leaves the deferred queue before step $p_t$, i.e.\ $\tauxy{u}{b - 1} < p_t$ (\cref{sec:events}).

At the start of each step $x$, at most $|\Nx{\Fsup}{t}[t] \setminus \Nx{\Fsup}{x}[x]|$ batches that read the list of $t$ are in the deferred queue. Indeed, choose a vertex $v \in Y_u \cap \Nx{\Fsup}{t}$ with $q_u(v) = b$ in each such batch $(u, b)$, and let $u'$ be the successor of $u$ in $\Lx{\Fsup}{v}{v}$. Since $v \in Y_u$, we have $x \le \tauxy{u}{b - 1} < u'$. So $\flx{\Fsup}{v}{x} = u$, which gives $(u, b) = (\flx{\Fsup}{v}{x}, q_{\flx{\Fsup}{v}{x}}(v))$, and $x \notin \Nx{\Fsup}{v}$, which gives $v \notin \Nx{\Fsup}{x}[x]$. So distinct batches have distinct vertices $v \in \Nx{\Fsup}{t}[t] \setminus \Nx{\Fsup}{x}[x]$. On the other hand, if $t \in \Mr{}{x}$ and $w \in Y_x \cap \Nx{\Fsup}{t}$, then \eqref{eq:pair} gives
\begin{equation}\label{eq:room}
|\Nx{\Fsup}{x}[x]| + |\Nx{\Fsup}{t}[t] \setminus \Nx{\Fsup}{x}[x]| = |\Nx{\Fsup}{x}[x] \cup \Nx{\Fsup}{t}[t]| \le q_x(w).
\end{equation}
So each new batch with first index $x$ that reads the list of $t$ has a bound of at least $|\Nx{\Fsup}{x}[x]|$ plus the number of batches that read the list of $t$ and are still in the deferred queue.

To prove \eqref{eq:count}, let $S$ be the set of pairs $(w, c)$ with $w \in \{u_0, \dots, u_{k - 1}\}$ and $|\Nx{\Fsup}{w}[w]| \le c \le \hxy{w}{w'}$, where $w'$ is the successor of $w$ in $\Lx{\Fsup}{z}{z}$. For each $w$, there are $1 + \hxy{w}{w'} - |\Nx{\Fsup}{w}[w]|$ such pairs, so $|S|$ is the right side of \eqref{eq:count}. We place each pair $(w, c) \in S$ at the step $\tauxy{w}{c - 1}$, which lies in $[w, w')$ by the adjunction, and count the batches with the following lemma.

\begin{lemma}\label{lem:greedy}
Let $[r_1, e_1], [r_2, e_2], \dots$ be a finite list of intervals of integers, and let $S$ be a finite set, each element of which is placed at an integer. Suppose that for every index $j$, more elements of $S$ are placed in $[r_j, e_j]$ than there are indices $i < j$ with $r_j \le e_i$. Then there are distinct elements $s_1, s_2, \dots \in S$ with each $s_j$ placed in $[r_j, e_j]$. In particular, the list has at most $|S|$ intervals.
\end{lemma}
\begin{proof}
Choose the elements in order, taking for each $j$ an element placed in $[r_j, e_j]$ that has not yet been chosen. Such an element exists, since an element chosen for an index $i < j$ with $e_i < r_j$ is placed outside $[r_j, e_j]$, so at most as many elements placed in $[r_j, e_j]$ have been chosen as there are indices $i < j$ with $r_j \le e_i$.
\end{proof}

We now prove \eqref{eq:count}. List the batches counted by its left side in order of their first index, and then of their bound, and give the batch $(u, b)$ the interval $[u, \tauxy{u}{b - 1}]$. Consider a batch $(x, b)$, and let it be the $r$-th batch with first index $x$. The earlier batches whose intervals end at or after $x$ are the $r - 1$ batches with first index $x$ and lesser bounds, and the batches with a first index $u < x$ that are in the deferred queue at the start of step $x$. Let $a$ be the number of the latter. By \eqref{eq:room} and the count before it, every batch with first index $x$ has a bound of at least $|\Nx{\Fsup}{x}[x]| + a$, and these bounds are distinct, so $b \ge |\Nx{\Fsup}{x}[x]| + a + r - 1$. For each integer $|\Nx{\Fsup}{x}[x]| \le c \le b$, let $y = \tauxy{x}{c - 1}$ and $w = \flx{\Fsup}{z}{y}$. Since $y \le \tauxy{x}{b - 1} < p_t$ (\cref{sec:events}), the vertex $w$ is one of $u_0, \dots, u_{k - 1}$, with $x \le w \le y < w'$, and $\tauxy{w}{c - 1} = y$, since $\tau^{\Fsup}(\cdot, c - 1)$ is constant on $[x, y]$. So $c \le \hxy{w}{w'}$ by the adjunction, and $|\Nx{\Fsup}{w}[w]| \le c$, either because $w = x$ or because $|\Nx{\Fsup}{w}[w]| < |\Nx{\Fsup}{w}[w - 1]| \le \hxy{x}{y} < c$. Hence, $(w, c)$ is a pair of $S$ placed at the step $y \in [x, \tauxy{x}{b - 1}]$. These $b - |\Nx{\Fsup}{x}[x]| + 1 \ge a + r$ pairs are distinct, more than the $a + r - 1$ earlier batches whose intervals end at or after $x$. By \cref{lem:greedy}, the batches counted by the left side of \eqref{eq:count} number at most $|S|$, which is its right side.

Finally, $R_0 = O(n + nm)$ and $R_0 = O(n + \Delta m^+)$ (\cref{sec:costs}), and $R_1$, $R_2$, and $R_3$ are each at most $T$ (\cref{sec:other,sec:counting}), which is at most $2(n - 1)m$ and at most $4\Delta m^+$ (\cref{thm:Tbound}), so $R = O(n + nm)$ and $R = O(n + \Delta m^+)$. Hence, the implementation of \cref{sec:costs} takes $O(m + n)$ space and $O(n + nm)$ and $O(n + \Delta m^+)$ time. This proves \cref{thm:cost}.

\section{Extensions}\label{sec:extensions}

In this section, we describe some ways to optimize the deferred minimum degree algorithm, as well as a variant that minimizes external degree.

\subsection{Optimizations}\label{sec:optimizations}

Aggressive absorption, pruning, supervariable detection, mass elimination, and dense row removal \cite{GL89, ADD96, ADD04} are techniques commonly used to improve the practical performance of minimum degree algorithms. All of these can be applied to the deferred minimum degree algorithm as well. We do not extend the bounds of \cref{thm:cost} to supervariable detection and mass elimination; the other techniques preserve them. Every technique except for dense row removal preserves the algorithm's exactness, and mass elimination preserves it only for the degree.

When the variable $x$ is eliminated from the quotient graph $\Qg{x - 1}$, its elements $\Mx{\Fsup}{x}{x - 1}$ are deleted. Aggressive absorption additionally deletes the elements $t \ne x$ in $\Mr{}{x}$ with $\Nx{\Fsup}{t}[x] \subseteq \Nx{\Fsup}{x}[x]$. Pruning removes edges from $Q$ with both endpoints in $\Nx{\Fsup}{x}[x]$. Both techniques can be implemented within a constant factor of the time needed to compute the bounds $b_w(x)$ of the neighbors $w \in \Nx{\Fsup}{x}[x]$, and their effect is only to shorten lists. Our C code uses both aggressive absorption and pruning.

Two vertices are \emph{true twins} in a graph if they have the same closed neighborhood. A \emph{supervariable} is a set of true twins in an elimination graph. Many minimum degree algorithms keep alongside the quotient graph a partition of its variables into supervariables. When a variable $x$ is eliminated, the rest of its supervariable is eliminated immediately afterward. Mass elimination additionally eliminates the variables $v \in \Nx{\Fsup}{x}[x]$ with $\Nx{E}{v}[x, x] \subseteq \Nx{\Fsup}{x}[x]$. Supervariables can be detected by partition refinement within a constant factor of the time needed to compute the bounds $b_w(x)$ of the neighbors $w \in \Nx{\Fsup}{x}[x]$ \cite{PT87}. More commonly, they are detected by hashing, which takes the same time if collisions are rare. If aggressive absorption and pruning are used, then mass elimination can be performed in constant time per neighbor $w \in \Nx{\Fsup}{x}[x]$. Our C code uses supervariable detection, and mass elimination is an option (\texttt{mass}), on by default.

A few vertices with large degree can slow down the minimum degree algorithm significantly, since they are eliminated late and their degrees are updated frequently. Dense row removal removes those vertices from the graph and computes an ordering of the subgraph, appending them to the end. The vertices can be detected and removed in linear time, and \cref{thm:cost} applies to the subgraph. While dense row removal can significantly improve performance, it makes the algorithm inexact. Our C code takes a number $\alpha$ as an option (\texttt{dense}) and removes vertices with more than $\max(16, \alpha\sqrt{n})$ neighbors.

\subsection{Priorities}\label{sec:priorities}

Stronger lower bounds, cheap upper bounds, and better tie-breaks can be used to improve the practical performance of the deferred minimum degree algorithm without losing the bounds of \cref{thm:cost} (without supervariables). Like the techniques of \cref{sec:optimizations} (minus dense row removal), they preserve the algorithm's exactness.

The set $\Nx{E}{v}[x, x]$ contains $\Nx{G}{v}[x]$, so it also contains the difference
\[
A_v(x) = \Nx{G}{v}[x] \setminus \Bigl(\{v\} \cup \bigcup_{t \in \Mx{\Fsup}{v}{x}} \Nx{\Fsup}{t}[x]\Bigr).
\]
Since $A_v(x)$ is disjoint from every set in the maximum \eqref{eq:lbound}, the sum $b_v(x) = \lfun{v}{x} + |A_v(x)|$ is a lower bound on the degree $|\Nx{E}{v}[x, x]|$. If pruning is used, then $A_v(x)$ is exactly the set of variables in the list of $v$, so $b_v(x)$ can be computed within a constant factor of the time needed to compute $\lfun{v}{x}$. Additionally, when $b_v(x)$ is computed, we can compare its value to the previous priority of $v$ minus one (its degree, if $v$ was in the degree queue, and its lower bound otherwise), taking the larger of the two numbers. This is correct because the degree of a vertex can fall by at most one between successive lower bound computations. With supervariables, we subtract the number of vertices eliminated since the previous computation instead of one. Our C code uses both techniques.

Amestoy, Davis, and Duff's AMD algorithm \cite{ADD96} uses upper bounds $c_v(x)$ on the degree $|\Nx{E}{v}[x, x]|$ that can be computed within a constant factor of the time needed to compute $\lfun{v}{x}$. Vertices inserted into the deferred queue can be immediately moved to the degree queue if $b_v(x) = c_v(x)$. This technique only removes work. Our C code uses it.

At every step, the deferred minimum degree algorithm moves into the degree queue the deferred vertices with priorities less than or equal to the degree queue's minimum priority. ``Less than or equal to'' can be changed to ``less than'' without losing exactness. This change preserves the bounds of \cref{thm:cost}. Under the old rule, vertices $v$ are inserted into the degree queue at most once between consecutive steps $x, z \in \{0\} \cup \Lx{\Fsup}{v}{v}$, in which case $b_v(x) \le \hxy{x}{z}$ and $x \in Z_v$. This is still true if vertices are inserted under the new rule, and \cref{alg:degree} removes all vertices of equal priority together, so every batch under the new rule is a subset of a batch under the old rule, and the sums bounded in \cref{sec:analysis} can only shrink. Our C code uses the new rule.

\subsection{Minimum external degree}\label{sec:external}

If supervariable detection is used, then the \emph{external degree} of a variable is its degree minus the size of its supervariable, that is, the number of its neighbors outside its supervariable. Liu observed that minimizing the external degree instead of the degree gives better orderings \cite{Liu85}, and AMD minimizes an upper bound on it \cite{ADD96}. Subtracting the size of the supervariable of $v$ from $b_v(x)$ gives a lower bound on the external degree of $v$. The external degree of a variable changes only when one of its neighbors is eliminated: its degree and its supervariable change only then, since supervariables are merged only among the neighbors of the pivot. The deferred minimum degree algorithm can therefore be adjusted to minimize the external degree instead, and the proof of \cref{thm:correct} carries over with external degrees in place of degrees. It eliminates a supervariable of minimum external degree in the current partition. Since external degrees also fall when supervariables grow, the comparison with the previous priority (\cref{sec:priorities}) must use degrees. We call this variant the \emph{deferred minimum external degree algorithm}. Minimizing the external degree is an option of our C code (\texttt{external}), on by default. The bounds of \cref{thm:cost} do not cover this variant, but empirically (\cref{sec:experiments}) the two algorithms run in the same time, and minimizing the external degree gives orderings with much less fill-in.

\section{Experiments}\label{sec:experiments}

\newcommand{\escount}{27}
\newcommand{\esmdgm}{0.93}
\newcommand{\esmedgm}{0.93}
\newcommand{\esbargm}{0.90}
\newcommand{\esmmdgm}{4.11}
\newcommand{\esmdLgm}{1.11}
\newcommand{\esmedLgm}{0.97}
\newcommand{\esbarLgm}{1.00}
\newcommand{\esmdLpc}{11}
\newcommand{\esmedfaster}{24}
\newcommand{\esmdFgm}{1.29}
\newcommand{\esmedFgm}{0.94}
\newcommand{\esexTgm}{1.04}
\newcommand{\exlhrA}{19}
\newcommand{\exlhrB}{15}
\newcommand{\exfinan}{26}
\newcommand{\esexrest}{2}
\newcommand{\elcount}{14}
\newcommand{\elmdgm}{0.73}
\newcommand{\elmedgm}{0.73}
\newcommand{\elbargm}{0.71}
\newcommand{\elmmdgm}{3.73}
\newcommand{\elmdLgm}{1.57}
\newcommand{\elmedLgm}{0.99}
\newcommand{\elbarLgm}{0.98}
\newcommand{\elmdLpc}{57}
\newcommand{\elmedfaster}{14}
\newcommand{\elmdFgm}{2.31}
\newcommand{\elmedFgm}{0.98}
\newcommand{\elexTgm}{1.04}
\newcommand{\elexmax}{8}
\newcommand{\elexbarbetter}{10}
\newcommand{\guptaT}{1.43}
\newcommand{\guptaLpc}{13}
\newcommand{\exTmax}{1.15}
\newcommand{\exTmaxname}{APPU}
\newcommand{\ehcount}{12}
\newcommand{\ehlo}{4}
\newcommand{\ehhi}{9}
\newcommand{\ehFlo}{11}
\newcommand{\ehFhi}{21}
\newcommand{\ehBlo}{0.94}
\newcommand{\ehBhi}{1.01}
\newcommand{\ehMMDT}{5}
\newcommand{\ehCcount}{13}
\newcommand{\ehCless}{2}
\newcommand{\ehCmore}{3}

We benchmark three configurations of our C code~\cite{MDC}, whose names mirror AMD's nomenclature. DMDEXA uses the default options, so it is the deferred minimum external degree algorithm of \cref{sec:external}, with the optimizations of \cref{sec:optimizations,sec:priorities}. DMDTRU turns off the option \texttt{external}, so it minimizes the degree. DMDBAR turns off another option, \texttt{exact}, also on by default: it omits deferral and gives each variable AMD's approximate external degree~\cite{ADD96}, an upper bound that it takes as exact, with one of AMD's three bounds tightened slightly. DMDEXA and DMDBAR thus differ only in how degrees are computed. Like AMD, our code detects supervariables by hashing. We benchmark them against SuiteSparse AMD~3.3.4~\cite{ADD04} and Liu's multiple minimum degree algorithm MMD~\cite{Liu85}, as implemented in METIS~5.2.1~\cite{KK98}. MMD ran with the multiple elimination tolerance $\delta = 0$ (METIS itself uses $\delta = 1$), so that each round eliminates only vertices whose external degree is the least at the start of the round. The timings are of release 1.0.0 of our code, whose repository also contains the benchmark scripts and raw results. All five codes use $64$-bit integers and were compiled by GCC~14.2 at \texttt{-O3 -march=native}. AMD ran with its default settings, which remove rows with more than $\max(16, 10\sqrt{n})$ entries off the diagonal as dense and order them last; our codes, with the default $\alpha = 10$ (\cref{sec:optimizations}), remove the same rows. MMD has no dense row removal of its own, so our driver removes the rows before calling it. With the dense rows removed, DMDTRU computes an exact minimum degree ordering of the remaining graph. Every run was sequential, on a shared node of the HiPerGator cluster at the University of Florida with two AMD EPYC 75F3 processors and $512$~GB of memory. The codes order a prebuilt symmetric graph, so no time is spent on symmetrization. The timed interval covers selecting the dense rows, copying the graph into working arrays allocated beforehand, and computing the ordering.

\begin{table}[!tbp]
\centering
\caption{The first test set. $n$ and $m$ are in thousands, and AMD's time is in seconds.}
\label{tab:small}
\small
\setlength{\tabcolsep}{2.5pt}
\begin{tabular}{@{}lrrrcccccccc@{}}
\toprule
& & & AMD & \multicolumn{4}{c}{time / AMD} & \multicolumn{4}{c@{}}{$|L|$ / AMD} \\
\cmidrule(lr){5-8} \cmidrule(l){9-12}
Matrix & $n$ & $m$ & time & \shortstack{DMD\\TRU} & \shortstack{DMD\\EXA} & \shortstack{DMD\\BAR} & MMD & \shortstack{DMD\\TRU} & \shortstack{DMD\\EXA} & \shortstack{DMD\\BAR} & MMD \\
\midrule
RAEFSKY3 & 21.2 & 734 & 0.007 & 0.96 & 0.97 & 0.95 & 2.13 & 1.06 & 1.00 & 1.00 & 1.01 \\
VENKAT01 & 62.4 & 828 & 0.018 & 0.87 & 0.89 & 0.87 & 2.08 & 1.07 & 1.00 & 1.00 & 1.00 \\
BCSSTK32 & 44.6 & 985 & 0.021 & 0.89 & 0.91 & 0.89 & 2.30 & 1.11 & 1.00 & 1.00 & 1.01 \\
EX19 & 12.0 & 124 & 0.005 & 0.86 & 0.87 & 0.87 & 1.12 & 1.07 & 1.00 & 1.00 & 1.01 \\
BCSSTK30 & 28.9 & 1{,}007 & 0.018 & 0.82 & 0.85 & 0.82 & 1.77 & 1.18 & 1.00 & 1.00 & 1.01 \\
CT20STIF & 52.3 & 1{,}274 & 0.038 & 0.79 & 0.79 & 0.77 & 2.33 & 1.20 & 1.01 & 1.01 & 1.02 \\
NASASRB & 54.9 & 1{,}311 & 0.038 & 0.87 & 0.88 & 0.87 & 2.25 & 1.15 & 0.99 & 0.99 & 1.02 \\
OLAFU & 16.1 & 500 & 0.010 & 0.96 & 0.97 & 0.95 & 2.65 & 1.08 & 0.99 & 1.00 & 0.99 \\
RAEFSKY1 & 3.2 & 145 & 0.002 & 0.94 & 0.96 & 0.94 & 2.53 & 1.03 & 1.00 & 1.00 & 1.00 \\
CRYSTK03 & 24.7 & 863 & 0.017 & 0.92 & 0.93 & 0.90 & 2.65 & 1.10 & 0.98 & 0.98 & 0.99 \\
RAEFSKY4 & 19.8 & 649 & 0.013 & 0.93 & 0.95 & 0.92 & 2.52 & 1.09 & 1.01 & 1.01 & 1.01 \\
CRYSTK02 & 14.0 & 477 & 0.009 & 0.94 & 0.95 & 0.93 & 2.56 & 1.07 & 0.99 & 0.99 & 0.99 \\
BCSSTK33 & 8.7 & 292 & 0.006 & 0.98 & 0.99 & 0.97 & 2.39 & 1.07 & 1.02 & 1.02 & 1.00 \\
BCSSTK31 & 35.6 & 573 & 0.020 & 0.90 & 0.92 & 0.89 & 2.31 & 1.17 & 1.01 & 1.00 & 1.01 \\
EX11 & 16.6 & 540 & 0.013 & 0.96 & 0.97 & 0.95 & 2.69 & 1.13 & 1.01 & 1.00 & 1.01 \\
FINAN512 & 74.8 & 261 & 0.047 & 0.91 & 0.79 & 0.78 & 56.2 & 1.78 & 0.74 & 1.01 & 1.76 \\
RIM & 22.6 & 862 & 0.031 & 0.85 & 0.86 & 0.84 & 1.54 & 1.08 & 1.01 & 1.00 & 1.00 \\
BBMAT & 38.7 & 1{,}274 & 0.103 & 0.86 & 0.89 & 0.84 & 5.88 & 1.07 & 1.01 & 1.00 & 0.99 \\
EX40 & 7.7 & 225 & 0.007 & 0.97 & 0.98 & 0.95 & 2.01 & 1.06 & 0.99 & 1.00 & 0.98 \\
WANG4 & 26.1 & 75.6 & 0.022 & 0.92 & 0.94 & 0.82 & 2.22 & 1.19 & 1.02 & 1.01 & 1.01 \\
LHR34 & 35.2 & 654 & 0.068 & 0.87 & 0.86 & 0.82 & 9.28 & 1.17 & 0.82 & 1.01 & 1.11 \\
WANG3 & 26.1 & 75.6 & 0.025 & 0.88 & 0.90 & 0.79 & 2.12 & 1.20 & 1.04 & 1.02 & 1.02 \\
LHR71 & 70.3 & 1{,}308 & 0.142 & 0.85 & 0.84 & 0.80 & 9.05 & 1.16 & 0.85 & 0.99 & 1.11 \\
ORANI678 & 2.5 & 85.4 & 0.016 & 1.02 & 1.04 & 1.01 & 23.3 & 1.00 & 1.00 & 1.00 & 1.00 \\
PSMIGR1 & 3.1 & 439 & 0.021 & 0.94 & 0.95 & 0.96 & 21.6 & 0.99 & 1.00 & 0.99 & 0.99 \\
APPU & 14.0 & 920 & 0.099 & 1.07 & 1.07 & 0.93 & 184 & 1.00 & 1.00 & 1.00 & 1.00 \\
GUPTA1 & 31.8 & 1{,}066 & 0.398 & 1.43 & 1.43 & 1.43 & 5.55 & 0.87 & 0.87 & 0.87 & 0.87 \\
\midrule
\multicolumn{4}{@{}l}{geometric mean} & 0.93 & 0.93 & 0.90 & 4.11 & 1.11 & 0.97 & 1.00 & 1.03 \\
 
\bottomrule
\end{tabular}
\end{table}

The first test set consists of the $26$ matrices of~\cite[Table~1]{ADD96} and GUPTA1. The second consists of $14$ of the $16$ matrices of~\cite[Table~4.1]{CBD25}, with up to $774$ million entries; STOKES and CUBE5317K were not available. The third consists of the g7jac matrices of the Hollinger group of the SuiteSparse collection~\cite{DH11}, Jacobians of a macroeconomic model stacked over $10$ to $200$ periods (\cref{sec:exact}). For an unsymmetric matrix $A$, we order the pattern of $A + A^T$, after permuting $A$ to a zero-free diagonal with a maximum transversal, as in~\cite{ADD96}, if necessary. Each matrix was ordered under $21$ random symmetric permutations ($5$ for GUPTA1 and the second set), the same for every code, and we report medians; a code that took more than $30$ seconds on a matrix ran only once. Besides the time, we report the number $|L|$ of nonzeros below the diagonal of the Cholesky factor, computed by symbolic factorization.

\begin{table}[!tbp]
\centering
\caption{The second test set. $n$ and $m$ are in millions, and AMD's time is in seconds.}
\label{tab:large}
\small
\setlength{\tabcolsep}{2.5pt}
\begin{tabular}{@{}lrrrcccccccc@{}}
\toprule
& & & AMD & \multicolumn{4}{c}{time / AMD} & \multicolumn{4}{c@{}}{$|L|$ / AMD} \\
\cmidrule(lr){5-8} \cmidrule(l){9-12}
Matrix & $n$ & $m$ & time & \shortstack{DMD\\TRU} & \shortstack{DMD\\EXA} & \shortstack{DMD\\BAR} & MMD & \shortstack{DMD\\TRU} & \shortstack{DMD\\EXA} & \shortstack{DMD\\BAR} & MMD \\
\midrule
ND24K & 0.072 & 14.3 & 0.723 & 0.95 & 0.98 & 0.94 & 7.30 & 1.14 & 1.00 & 1.00 & 1.03 \\
LDOOR & 0.952 & 20.8 & 0.753 & 0.73 & 0.76 & 0.67 & 2.55 & 1.12 & 1.01 & 1.00 & 1.00 \\
SERENA & 1.39 & 31.4 & 2.20 & 0.71 & 0.72 & 0.69 & 3.91 & 1.54 & 1.00 & 0.97 & 1.04 \\
DIELFILTER & 1.10 & 44.1 & 1.48 & 0.75 & 0.76 & 0.74 & 1.43 & 1.46 & 0.99 & 0.99 & 0.99 \\
ML\_GEER & 1.50 & 54.7 & 2.27 & 0.74 & 0.74 & 0.73 & 2.46 & 1.16 & 1.00 & 0.99 & 0.99 \\
FLAN\_1565 & 1.56 & 56.3 & 4.69 & 0.72 & 0.72 & 0.70 & 3.13 & 1.29 & 1.01 & 1.00 & 1.03 \\
CUBE\_COUP & 2.16 & 61.1 & 3.15 & 0.71 & 0.72 & 0.69 & 4.36 & 1.50 & 0.97 & 1.02 & 1.01 \\
BUMP\_2911 & 2.91 & 62.4 & 4.57 & 0.72 & 0.72 & 0.70 & 3.92 & 1.79 & 0.97 & 1.00 & 1.01 \\
HV15R & 2.02 & 162 & 8.05 & 0.79 & 0.78 & 0.75 & 9.39 & 1.45 & 0.97 & 0.94 & 0.96 \\
QUEEN\_4147 & 4.15 & 156 & 9.05 & 0.70 & 0.71 & 0.70 & 3.61 & 1.59 & 0.95 & 0.95 & 0.96 \\
GUENDA11M & 11.5 & 251 & 20.5 & 0.76 & 0.77 & 0.68 & 4.06 & 2.16 & 1.03 & 1.01 & 0.99 \\
AGG14M & 14.1 & 308 & 25.7 & 0.69 & 0.70 & 0.68 & 4.48 & 1.95 & 0.99 & 0.96 & 0.99 \\
RTANIS44M & 44.8 & 351 & 183 & 0.63 & 0.64 & 0.65 & 2.72 & 2.47 & 0.99 & 0.92 & 0.95 \\
NLPKKT240 & 28.0 & 373 & 373 & 0.62 & 0.63 & 0.64 & 4.35 & 1.96 & 1.02 & 0.98 & 1.09 \\
\midrule
\multicolumn{4}{@{}l}{geometric mean} & 0.73 & 0.73 & 0.71 & 3.73 & 1.57 & 0.99 & 0.98 & 1.00 \\
 
\bottomrule
\end{tabular}
\end{table}

\subsection{Time and fill-in}\label{sec:time}

\Cref{tab:small,tab:large} list, for each matrix, its size, AMD's ordering time, the times of the other four codes relative to AMD's, and the fill-in of their orderings relative to AMD's. Our codes are a little faster than AMD on the first set and faster on the second: in geometric mean, DMDTRU, DMDEXA, and DMDBAR take $\esmdgm$, $\esmedgm$, and $\esbargm$ times AMD's time on the first set and $\elmdgm$, $\elmedgm$, and $\elbargm$ times on the second. DMDEXA is faster than AMD on $\esmedfaster$ of the $\escount$ matrices of the first set and on $\elmedfaster$ of the $\elcount$ matrices of the second. MMD takes $\esmmdgm$ times AMD's time on the first set and $\elmmdgm$ times on the second. DMDEXA's and DMDBAR's orderings are as good as AMD's. DMDTRU's are worse, with $\esmdLpc\%$ and $\elmdLpc\%$ more fill-in than AMD's in geometric mean, since minimum external degree gives better orderings than minimum degree~\cite{Liu85}. Factorization flop counts follow the same pattern: in geometric mean, DMDEXA's are $\esmedFgm$ and $\elmedFgm$ times AMD's on the two sets, and DMDTRU's are $\esmdFgm$ and $\elmdFgm$ times. The bounds of \cref{thm:cost} do not cover supervariables, so for all three codes we report measurements alone.

DMDBAR and AMD compute nearly the same approximate degrees, so the difference between their times is one of implementation. DMDBAR and DMDEXA share their implementation and differ only in how degrees are computed, so the difference between their times is the cost of exact degrees. In geometric mean, DMDEXA takes $\esexTgm$ and $\elexTgm$ times DMDBAR's time on the two sets, and at most $\exTmax$ times, on \exTmaxname.

GUPTA1 is the one matrix on which AMD is much faster than our codes, which take $\guptaT$ times its time. The difference lies in the treatment of dense rows. Both codes set aside the same rows, but AMD initializes the degree of every other vertex to its degree in the whole graph, dense neighbors included, and never corrects it, while our codes compute degrees in the graph without the dense rows. AMD therefore postpones the vertices adjacent to dense rows. Its ordering has more fill-in (ours have $\guptaLpc\%$ less), but the neighbors of each pivot are adjacent to about $87$ elements on average, against $266$ in our orderings, so AMD does less work. Given AMD's initial degrees, DMDBAR reproduces AMD's ordering and runs at AMD's speed. AMD's convention mixes two consistent ones: ordering the graph without the dense rows, as we do, and keeping the dense rows in the degrees while never eliminating them before the end.

\subsection{Exact degrees}\label{sec:exact}

\begin{table}[!tbp]
\centering
\caption{The third test set: the g7jac matrices. $n$ and $m$ are in thousands, and AMD's time is in seconds.}
\label{tab:hollinger}
\small
\setlength{\tabcolsep}{2.5pt}
\begin{tabular}{@{}lrrrcccccccc@{}}
\toprule
& & & AMD & \multicolumn{4}{c}{time / AMD} & \multicolumn{4}{c@{}}{$|L|$ / AMD} \\
\cmidrule(lr){5-8} \cmidrule(l){9-12}
Matrix & $n$ & $m$ & time & \shortstack{DMD\\TRU} & \shortstack{DMD\\EXA} & \shortstack{DMD\\BAR} & MMD & \shortstack{DMD\\TRU} & \shortstack{DMD\\EXA} & \shortstack{DMD\\BAR} & MMD \\
\midrule
G7JAC010 & 2.9 & 15.0 & 0.002 & 0.93 & 0.95 & 0.93 & 2.41 & 1.00 & 0.93 & 0.97 & 0.92 \\
G7JAC020 & 5.8 & 36.0 & 0.006 & 0.88 & 0.89 & 0.88 & 2.89 & 0.93 & 0.89 & 0.94 & 0.90 \\
G7JAC040 & 11.8 & 94.2 & 0.017 & 0.83 & 0.84 & 0.87 & 4.08 & 0.97 & 0.91 & 1.00 & 0.92 \\
G7JAC050SC & 14.8 & 129 & 0.023 & 0.82 & 0.82 & 0.85 & 4.74 & 0.95 & 0.94 & 0.98 & 0.92 \\
G7JAC060 & 17.7 & 164 & 0.029 & 0.81 & 0.82 & 0.85 & 5.23 & 0.96 & 0.92 & 0.99 & 0.92 \\
G7JAC080 & 23.7 & 233 & 0.042 & 0.82 & 0.83 & 0.87 & 6.03 & 0.97 & 0.92 & 0.99 & 0.92 \\
G7JAC100 & 29.6 & 303 & 0.057 & 0.82 & 0.83 & 0.87 & 6.50 & 0.98 & 0.92 & 0.99 & 0.93 \\
G7JAC120 & 35.5 & 373 & 0.071 & 0.82 & 0.83 & 0.86 & 6.63 & 0.99 & 0.93 & 1.00 & 0.93 \\
G7JAC140 & 41.5 & 442 & 0.084 & 0.82 & 0.83 & 0.87 & 6.85 & 1.01 & 0.95 & 1.01 & 0.95 \\
G7JAC160 & 47.4 & 512 & 0.100 & 0.82 & 0.83 & 0.85 & 6.93 & 1.00 & 0.93 & 1.01 & 0.95 \\
G7JAC180 & 53.4 & 582 & 0.116 & 0.80 & 0.81 & 0.84 & 6.88 & 0.99 & 0.93 & 0.99 & 0.94 \\
G7JAC200 & 59.3 & 651 & 0.131 & 0.82 & 0.83 & 0.86 & 7.29 & 1.00 & 0.93 & 1.00 & 0.94 \\
\midrule
\multicolumn{4}{@{}l}{geometric mean} & 0.83 & 0.84 & 0.87 & 5.25 & 0.98 & 0.92 & 0.99 & 0.93 \\
 
\bottomrule
\end{tabular}
\end{table}

Exact degrees rarely change the fill-in. On the first set, DMDEXA's and DMDBAR's orderings differ by at most $\esexrest\%$ on all but three matrices: on FINAN512, LHR34, and LHR71, DMDEXA's have $\exfinan\%$, $\exlhrA\%$, and $\exlhrB\%$ less fill-in than DMDBAR's. On the second set, they differ by at most $\elexmax\%$, and neither is consistently better. The three differences are not an artifact of tie-breaking: on FINAN512, about $4{,}000$ vertices tie for the least degree at a typical step, but when ties are broken at random, the fill-in of orderings computed with exact degrees and that of orderings computed with approximate degrees fall in disjoint ranges. On LHR34 and LHR71, the differences appear only after the permutation to a zero-free diagonal, and the choice of transversal alone changes the fill-in of every code by up to $18\%$.

AMD's approximate degree of a vertex $v$ is the upper bound of \cref{sec:priorities}. It counts a variable once for each element adjacent to both $v$ and the variable, so it overestimates the degrees of vertices adjacent to many elements with overlapping neighborhoods, and these vertices are passed over even when their degrees are least.

To see whether exact degrees ever matter for a class of matrices that arises in practice, we narrow in on the g7jac matrices of the Hollinger group (\cref{tab:hollinger}). Each is the Jacobian of CEPII's G7marmotte, an overlapping-generations model of the social security systems of the G7 countries, stacked over $10$ to $200$ periods: the model looks forward, so it is solved for all periods at once, and its Jacobian has a block of $297$ variables and equations for each period. On every one of these matrices, DMDEXA's orderings have $\ehlo$--$\ehhi\%$ less fill-in and require $\ehFlo$--$\ehFhi\%$ fewer operations to factor than DMDBAR's, whose orderings have $\ehBlo$ to $\ehBhi$ times AMD's fill-in. MMD, which also uses exact external degrees, matches DMDEXA's fill-in but takes about $\ehMMDT$ times AMD's time. About a fifth of the variables are widely shared: each appears in equations of a median of $2$ to $36$ periods, growing with the number of periods, and up to about $50$ periods before or after its own, presumably because each generation of the model lives for about that long. Eliminating the other variables of consecutive periods creates elements that contain overlapping sets of these variables, none of which contains another. AMD's approximation counts the overlaps repeatedly, overestimates the degrees of the widely shared variables, and postpones them. At $8$ to $14\%$ of its pivots, it passes over a vertex of minimum degree that lies in $9$ to $13$ elements, against about $2$ for the pivot it chooses, and whose degree it overestimates by $43$ to $66\%$. Of the variables that AMD and DMDBAR leave to the end but DMDEXA does not, $60$ to $77\%$ are widely shared, and AMD's final front is wider than DMDEXA's by a median of $17\%$, and by up to $33\%$. If DMDBAR computes exact degrees for the widely shared variables only, it recovers, in geometric mean, about three quarters of the difference between its fill-in and DMDEXA's; if it computes them for the other variables only, it recovers about two fifths. The results do not carry over to the other two models of the Hollinger group, jan99jac and mark3jac: on their $\ehCcount$ matrices, DMDEXA's orderings have between $\ehCless\%$ less and $\ehCmore\%$ more fill-in than DMDBAR's. Their widely shared variables appear in equations of a median of at most $14$ periods (jan99jac) and $3$ periods (mark3jac). AMD's approximation passes over a vertex of minimum degree more often on these matrices ($16$ to $31\%$ of its pivots), but by smaller margins: the vertex lies in $4$ to $10$ elements, and its degree is overestimated by $21$ to $35\%$. AMD's final front is about as wide as DMDEXA's.

\section{Conclusion}\label{sec:conclusion}
In this paper, we have introduced a \emph{deferred minimum degree algorithm} that finds minimum degree orderings in $O(nm)$ time and $O(m + n)$ space, with output-sensitive running time $O(\Delta m^+)$. The time is optimal under SETH~\cite{CFF21}. We also show that deferral can be used to make AMD's algorithm exact, so that it computes exact external degrees instead of approximate ones. In our experiments, this variant runs faster than AMD, computing orderings of similar quality.

\section*{Declarations}
\textbf{Funding.} Research supported by the AFOSR University Center of Excellence on Compositional Dynamics, Optimization, and Control.

\smallskip\noindent
\textbf{Use of AI tools.} The C implementation and the benchmarking code were written by Claude (Anthropic) at the authors' direction. The authors assume responsibility for all content.

{\small
\setlength{\bibsep}{0.5pt plus 0.5pt}
\needspace{6\baselineskip}
\bibliographystyle{siamplain}
\bibliography{refs}
}

\end{document}